\documentclass{aa}  
\usepackage{ulem}
\usepackage{graphicx}
\usepackage{subfigure}
\usepackage{txfonts,textcomp}
\usepackage{booktabs}
\usepackage[switch,modulo]{lineno}
\usepackage[colorlinks=true,linkcolor=red,anchorcolor=blue,citecolor=blue,filecolor=black,urlcolor=blue]{hyperref}
\usepackage[dvipsnames]{xcolor}
\usepackage{orcidlink}

\newcommand{\CII}{[\ion{C}{II}]158\,$\mu$m}
\newcommand{\CIIshort}{[\ion{C}{II}]}

\newcommand{\oiii}{[O\,\textsc{iii}]}
\newcommand{\nii}{[N\,\textsc{ii}]}
\newcommand{\Ha}{H$\alpha$}
\newcommand{\Hb}{H$\beta$}
\newcommand{\kms}{km~s$^{-1}$}
\newcommand{\feii}{\ion{Fe}{II}}

\begin{document} 
    \title{GA-NIFS: Unveiling Feedback, Environment and Black Hole Growth of Two Quasars at $z \sim 6.5$ with the sRMS Technique}

   \author{C. Prieto-Jim\'enez\inst{\ref{inst:CAB}}$^{,}$ \inst{\ref{inst:UCM}} \orcidlink{0009-0005-4109-161X}, 
   M. Perna \inst{\ref{inst:CAB}} \orcidlink{0000-0002-0362-5941}, 
   S. Arribas \inst{\ref{inst:CAB}} \orcidlink{0000-0001-7997-1640},
   I.~Lamperti \inst{\ref{inst:CAB}}\orcidlink{0000-0003-3336-5498},
  M.~Marshall \inst{\ref{losalamos}}\orcidlink{0000-0001-6434-7845},
   B.~Rodríguez~del~Pino \inst{\ref{inst:CAB}}~\orcidlink{0000-0001-5171-3930},
   A.~J.~Bunker \inst{\ref{iOxf}} \orcidlink{0000-0002-8651-9879}, 
   R.~Maiolino \inst{\ref{iKav}}$^{,}$\inst{\ref{iCav}}$^{,}$\inst{\ref{iUCL}}\orcidlink{0000-0002-4985-3819},
  H.~Übler \inst{\ref{iMPE}} \orcidlink{0000-0003-4891-0794},
  E.~Bertola \inst{\ref{iOAA}} \orcidlink{0000-0001-5487-2830},
  G.~Cresci\inst{\ref{iOAA}}~\orcidlink{0000-0002-5281-1417},
  E.~Parlanti \inst{\ref{iMPE}}$^{,}$\inst{\ref{sns}}\orcidlink{0000-0002-7392-7814},
  B.~Trefoloni \inst{\ref{sns},\ref{iOAA}} \orcidlink{0009-0007-3295-8669},
  L.~Ulivi  \inst{\ref{inst:CAB}}\orcidlink{0009-0001-3291-5382},
  G.~Venturi \inst{\ref{iOAA}} \orcidlink{0000-0001-8349-3055}, 
  S.~Zamora \inst{\ref{sns}} \orcidlink{0000-0003-4546-897X}, 
  J.~\'Alvarez-M\'arquez\inst{\ref{inst:CAB}}\orcidlink{0000-0002-7093-1877},
  P.~\'Alvarez-Martín \inst{\ref{inst:CAB}}$^{,}$ \inst{\ref{inst:UCM}} \orcidlink{0009-0004-7110-4867},
  E.~Piconcelli \inst{\ref{iRoma}} \orcidlink{0000-0001-9095-2782},
  L.~Zappacosta \inst{\ref{iRoma}} \orcidlink{0000-0001-6114-9173} }

    \institute{Centro de Astrobiolog\'{\i}a (CAB), CSIC-INTA, Ctra. de Ajalvir km 4, Torrej\'on de Ardoz, E-28850, Madrid, Spain\\  \email{cprieto@cab.inta-csic.es} \label{inst:CAB}
    \and Departamento de F\'{i}sica de la Tierra y Astrof\'{i}sica,
    Facultad de Ciencias F\'{i}sicas, Universidad Complutense de Madrid, E-28040, Madrid, Spain \label{inst:UCM}
    \and
            Los Alamos National Laboratory, Los Alamos, NM 87545, USA \label{losalamos}
    \and    
            Department of Physics, University of Oxford, Denys Wilkinson Building, Keble Road, Oxford OX1 3RH, UK\label{iOxf}
    \and
            Kavli Institute for Cosmology, University of Cambridge, Madingley Road, Cambridge, CB3 0HA, UK\label{iKav}
    \and
           Cavendish Laboratory - Astrophysics Group, University of Cambridge, 19 JJ Thomson Avenue, Cambridge, CB3 0HE, UK\label{iCav}
    \and
            Department of Physics and Astronomy, University College London, Gower Street, London WC1E 6BT, UK\label{iUCL}  
    \and
            Max-Planck-Institut f\"ur extraterrestrische Physik (MPE), Gie{\ss}enbachstra{\ss}e 1, 85748 Garching, Germany\label{iMPE}
    \and 
            INAF - Osservatorio Astrofisico di Arcetri, Largo E. Fermi 5, I-50125 Firenze, Italy\label{iOAA}
    \and
            Scuola Normale Superiore, Piazza dei Cavalieri 7, I-56126 Pisa, Italy \label{sns}
    \and
            INAF, Osservatorio Astronomico di Roma, Via Frascati 33, I-00040 Monte Porzio Catone, Italy \label{iRoma}
   }

   \date{Received date / Accepted date}

\abstract 
{We present JWST/NIRSpec Integral Field Spectroscopy (IFS) observations of HSC J0859+0022 and VDES J0224-4711, two type-1 quasars (QSOs) at redshifts 6.39 and 6.52, respectively, observed as part of the program `Galaxy Assembly with NIRSpec IFS' (GA-NIFS). The observations cover the rest-frame optical spectra at a resolution of R\,$\sim$\,2700. We performed a detailed emission-line analysis of the data cubes by applying the novel spatial root mean square (sRMS) technique, allowing a robust characterization of the narrow- and broad-line region properties. We analyzed the H$\beta$ and H$\alpha$ emission lines to derive black hole masses of $\rm M_{\rm BH}=(4.2^{+9.0}_{-3.1}) \times 10^{8}\,M_\odot$ and  $(3.4^{+9.1}_{-2.5}) \times 10^{9}\,\rm M_\odot$, respectively. In the case of HSC J0859+0022, this value is one order of magnitude higher than the previously estimated using Mg\,\textsc{ii}. We characterized the ionized outflows in both sources, with \Hb-based mass outflow rates and kinetic powers of $150\pm40$ $\rm M_\odot$~yr$^{-1}$ and 0.002\,$\rm L_{bol}$, respectively, for HSC J0859+0022, and $2550^{+750}_{-1520}$ $\rm M_\odot$~yr$^{-1}$ and 0.1\,$\rm L_{bol}$ for VDES J0224-4711. 
We performed QSO-host decomposition, revealing the presence of [O\,\textsc{iii}]-emitting sources likely associated with companion galaxies around both QSOs (with velocity shifts with respect to the QSO up to $\approx$ $600$\,\kms), providing new evidence of complex environments around these systems.
These results highlight the power of NIRSpec IFS observations to simultaneously probe QSO hosts, their immediate environments, and the processes driving black hole growth and galaxy evolution~at~$z>6$.}

\titlerunning{GA-NIFS: J0859 and J0224}
\authorrunning{C. Prieto-Jiménez }
             

\maketitle

\section{Introduction} \label{introduction}

The \textit{James Webb} Space Telescope (JWST, \citealt{Gardner23}) is transforming our understanding of star-forming galaxies and active galactic nuclei (AGN) formation. High-redshift quasars (QSOs), powered by rapidly accreting supermassive black holes (SMBHs), are among the most extreme objects in the Universe and raise questions about the nature of the first black hole (BH) seeds and BH growth mechanisms (e.g., \citealt{fan_2023}). 

Thanks to its unprecedented sensitivity in the near- and mid-infrared, JWST enables the detailed study of galaxies and QSOs in the early Universe. At redshifts \textit{z}\,$\sim$\,6, the Epoch of Reionization (EoR; \citealt{fan_carilli_2006}), optical nebular emission lines are shifted into the infrared wavelength range, making them accessible to JWST but not from the ground. This capability allows us to probe the physical conditions of the interstellar medium (ISM), measure BH masses through broad emission lines, and investigate the connection between BH growth and host galaxy properties (e.g., \citealt{stone24,loiacono_2024,maiolino_24_agn, juodzbalis_jades_2026, ubler_26_review}).

Since the discovery of the first QSO at $z>6$ (\citealt{fan_2001}), extensive observational campaigns have gradually built a sample of high-redshift QSOs. Over two decades of searches have identified several hundred QSOs at $z>6$  (e.g., \citealt{matsuoka_2016, reed_17, matsuoka_18, reed+19, wang_19, Yang+23, matsuoka_25, yang_26_euclid}), reaching the current redshift record of \textit{z}~=~8.13 (\citealt{wolf_euclid}). 
These QSOs are already active when the Universe was less than 1 Gyr old and typically host BHs with masses $\sim$\,10$^9$\,--\,10$^{10}$ M$_\odot$ (e.g., \citealt{yang21,Mazzucchelli23}). Their existence during the EoR may pose a significant challenge to current models of SMBH formation and growth (\citealt{inayoshi2020}).

A key requirement for constraining BH seeding and growth scenarios is the reliable measurement of SMBH masses in high-redshift QSOs. In the local Universe, the most robust measurements are obtained through reverberation mapping of broad emission lines  (\citealt{Blandford_1982, peterson_1993}; see also \citealt{cackett_21} for a review). At high redshift, however, such measurements become increasingly difficult due to the shift of optical broad lines towards the infrared, cosmological time dilation, and the reduced variability amplitude of very luminous QSOs (e.g., \citealt{shen_2024}). Consequently, the most widely used method for estimating BH masses in distant QSOs relies on single-epoch (SE) virial estimators (e.g., \citealt{Vestergaard_2006}). These estimators exploit the empirical relationship between the broad-line region (BLR) radius and the AGN luminosity, enabling a proxy measurement of the BLR size from a single spectrum. While powerful and widely applied, SE mass estimates carry systematic uncertainties of order 0.4\,--\,0.5 dex and may be affected by non-virial BLR motions and luminosity-dependent effects, particularly in extremely luminous QSOs (e.g., \citealt{fries_24, bertemes_25}).

Recent advances with the NIRSpec/JWST instrument  have begun to reveal the rest-frame optical properties of QSO host galaxies at $z>3$ with unprecedented sensitivity and spatial resolution (e.g., \citealt{Marshall_2023, Perna+23, vayner_25}). These observations have enabled the detection of extended emission in diagnostic lines such as [O\,\textsc{iii}] and H$\alpha$, providing new insights into physical properties and kinematics, including those of AGN-driven ionized outflows and the impact of AGN feedback (e.g., \citealt{ubler2023}).

Indeed, widespread outflows have now been observed in multiple gas phases in high-redshift QSOs, including ionized and molecular components (e.g., \citealt{brusa_18, cresci_23, salak_24, bischetti_25, spilker_25, zamora_25, liu_26}). These outflows can expel large amounts of gas from the host galaxy, in some cases exceeding the observed star-formation rates (SFRs; \citealt{venturi_2025}), suggesting that AGN feedback may play a crucial role in regulating early galaxy evolution. Long-lasting outflow events with similar energetics could significantly deplete the gas reservoirs of their host galaxies (e.g., \citealt{perna_18, bertola24}). The simultaneous measurement of outflow properties and reliable BH masses, enabled by rest-frame optical line tracers such as H$\beta$, is therefore critical for linking SMBH growth to galaxy-scale feedback during the EoR (\citealt{Marshall_2023}).

The interpretation of emission-line profiles in type-1 QSOs is complicated by the dominance of the bright, spatially unresolved nuclear continuum and BLR emission over fainter, narrower components arising from the narrow-line region (NLR) and the H\,{\sc ii} regions of the host galaxy. Although integral field spectroscopy (IFS) provides spatial information that can help disentangle these contributions, the relevant spatial variations may occur on scales comparable or smaller than the angular resolution, particularly in the compact hosts of distant QSOs, and therefore remain difficult to isolate through conventional spaxel-by-spaxel analyses. To address this challenge, in this work 
we employ the spatial root mean square (sRMS) technique (\citealt{perna_26_srms}), which exploits spatial variations  in the immediate surroundings of the QSO, on scales within the point-spread function (PSF) of the IFS data. 
The kinematic constraints derived from the sRMS spectrum are then used to guide the fitting of the integrated spectrum, helping to reduce degeneracies between the narrow- and broad-line components.  We apply this approach to two QSOs at $z\approx$~6: HSC J0859+0022 (\citealt{matsuoka_2016}), hereafter J0859, and VDES J0224-4711 (\citealt{reed_17}), hereafter J0224, providing new constraints on their BH masses and host-galaxy properties. By analyzing their spectral features and emission-line properties, we aim to understand the growth of SMBHs and the role of QSO feedback in the early Universe.

The two QSOs were selected to probe different regimes of BH growth and feedback at the EoR. J0859 has a bolometric luminosity of L$_{\rm bol}=5.3\times 10^{45}~\mathrm{erg\ s^{-1}}$ (\citealt{onoue_2019}), making it one of the least luminous high-$z$ QSOs 
(\citealt{yang_26_euclid}). At $z\sim6.4$, this QSO hosts a relatively low-mass SMBH, with UV-based mass estimates, C\,\textsc{iv}\,$\lambda$1549 and Mg\,\textsc{ii}\,$\lambda$2798, of $\sim$\,1\,--\,4\,$\times10^{7}$ M$_\odot$, accreting close to the Eddington limit \citep{onoue_2019}, 
while its host appears consistent with a typical star-forming galaxy at this epoch (\citealt{izumi2018}). 
In contrast, J0224 is substantially more luminous (L$_{\rm bol}\sim 10^{47}\mathrm{erg\ s^{-1}}$; \citealt{Yang+23}), and was selected because JWST/NIRCam Wide Field Slitless Spectroscopy (WFSS) observations in F356W revealed an exceptionally broad \oiii\ line, with a blue wing extending to $\sim$\,~--~1700~\kms, indicating a very fast outflow (\citealt{Yang+23}). Such velocities are comparable to those reported in the most extreme cases in the literature (e.g., \citealt{perrotta_19, villar-martin_20, liu_26}). 
These two targets therefore offer complementary laboratories for studying QSOs at the EoR, spanning a relatively faint, rapidly accreting system and a luminous QSO with extreme ionized-gas kinematics.

This paper is organized as follows. The observations and data reduction are presented in Sect.~\ref{observations}. In Sect.~\ref{analysis} we outline our analysis methods. In Sect.~\ref{results} we present the results of
the analysis. 
In Sect.~\ref{discussion} we discuss the BH mass growth and the BH -- host co-evolution. Our conclusions are presented in Sect.~\ref{conclusions}. 
In the Appendix, we discuss the possible Narrow Line Seyfert 1-like nature of J0859 and present the properties of a $z=2$ galaxy identified in the vicinity of J0224. 
In this paper, we assume a flat lambda cold dark matter 
cosmology with $\Omega_\mathrm{m}$\,=\,0.310, and $H_0$\,=\,67.7\,km\,s$^{-1}$\,Mpc$^{-1}$ \citep{PlanckCollaboration18VI}. With these parameters, 1$^{\prime\prime}$ corresponds to 5.64\,kpc at $z$\,=\,6.39,  
and to 5.57\,kpc at $z$\,=\,6.52; 
the age of the Universe is 857 Myr and 835 Myr at the respective redshifts. 
We use vacuum emission line wavelengths throughout the paper. 

\section{Observations and data calibration} \label{observations}

J0859 and J0224 were observed with NIRSpec IFS (\citealt{jacobsen_22}; \citealt{boker_2022}) in Cycle 3 (PID 4528, PI: Kate Isaak) as part of the NIRSpec IFS GTO program “Galaxy Assembly with NIRSpec Integral Spectroscopy” (GA-NIFS \footnote{\url{https://ga-nifs.github.io}}; e.g., \citealt{Lamperti2024, perna_2025_compton_thick, perna_2025_duals, trefoloni_25_ganifs, Scholtz_25, Ulivi2026a}). 
The filter used was F290LP and the grating element G395H. The covered wavelength range is 2.87\,--\,5.27 $\mu$m, with a gap at $\approx$ 4.0\,--\,4.3 $\mu$m corresponding to the separation between the NIRSpec detectors.

J0859 and J0224 were observed  on 18 December and on 11 October 2024, respectively. The observations were taken with the NRSIRS2 readout pattern with one integration per exposure and 12 groups for J0859 and 9 groups for J0224. The dithering strategy was medium-size cycling, with 10 points for J0859 and 13 points for J0224, for total exposure times of 8899\,s and 8724\,s, respectively.

The raw data were retrieved from the Barbara A. Mikulski Archive for Space Telescopes (MAST) and processed using the \textit{JWST} Science Calibration Pipeline (v2.0.0) with Calibration Reference Data System (CRDS) context {\it jwst\_1295.pmap}. 
In addition to the default pipeline, we applied a set of custom procedures to improve data quality. These include the correction of $1/f$ (pink) noise and masking of residual cosmic rays and signal from failed open shutters. We 
resampled the data to a spatial scale of $0.05''$ per spaxel using the drizzle algorithm. A detailed description of all steps is provided in \citet{perna26_ring}. 

The noise estimation from the ERR cube produced by the NIRSpec pipeline underestimates the noise in the data. We therefore rescaled the ERR extension to the estimated spatial noise of our data by calculating the standard deviation at each wavelength in regions without source emission. Thus, the final error spectrum is on average 30\% larger than in the original ERR array.


\begin{figure*}
\centering
\includegraphics[width=0.97\textwidth]{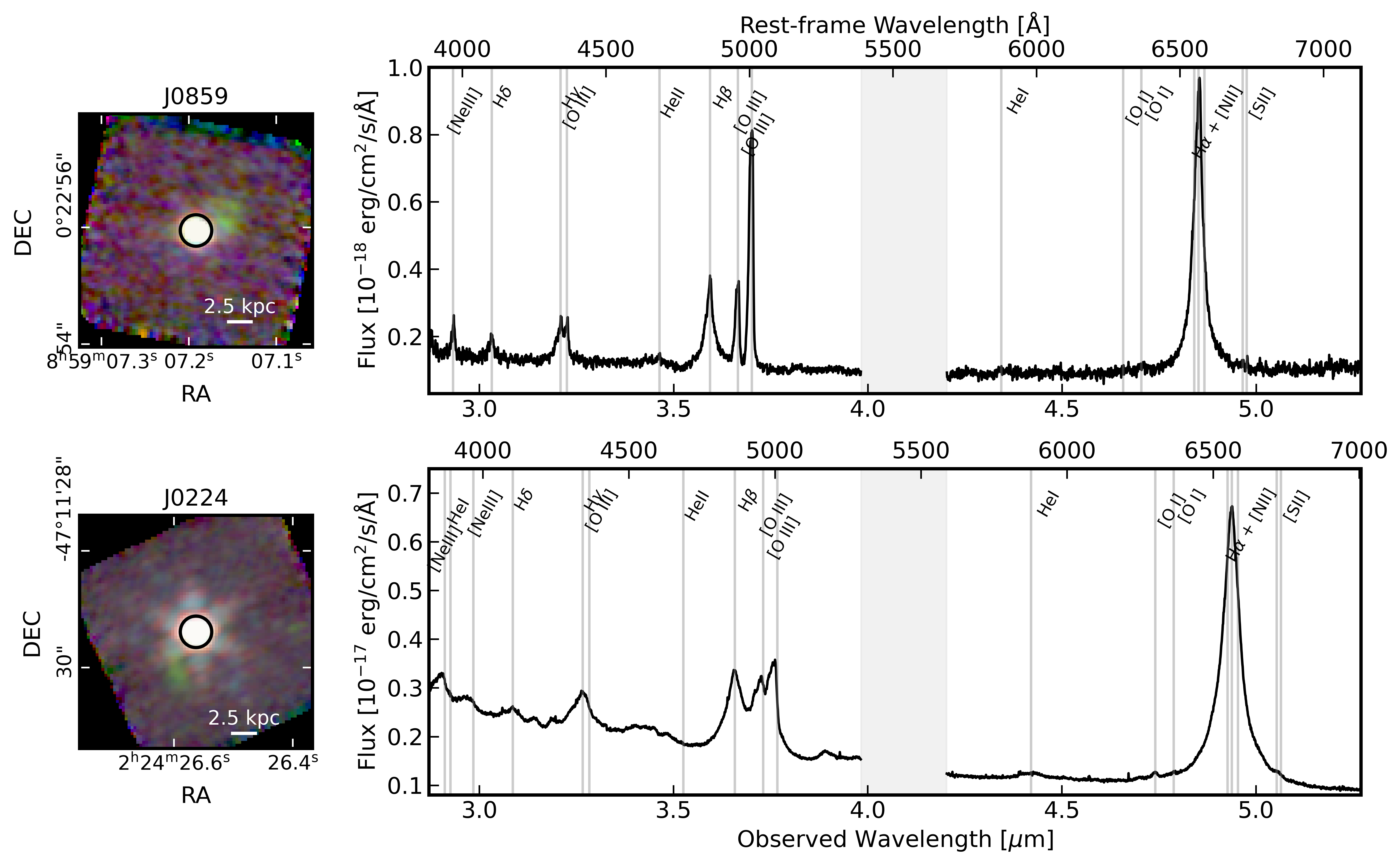}
\caption{Left panels: Three color images of the QSOs J0859 (top) and J0224 (bottom). The black circles represent the 0.27\arcsec aperture (3.5\,$\sigma_{\rm PSF}$, where $\sigma_{\rm PSF}$ is the width of the PSF) used to obtain the integrated spectra. Top left panel: in red, green and blue we show the H$\alpha$ emission (4.8,\,4.9) $\mu$m, [O\,\textsc{iii}] (3.68,\,3.71) $\mu$m and the stellar continuum (3.2,\,3.28) $\mu$m, respectively. Bottom left panel: in red is represented the H$\alpha$ emission (4.89,\,4.98) $\mu$m, in green, [O\,\textsc{iii}] (3.74,\,3.77) $\mu$m and in blue, the continuum (3.55,\,3.6) $\mu$m. Right panel: NIRSpec F290LP/G395H integrated spectra of J0859 (top) and J0224 (bottom). Vertical lines show the main emission lines, gray bands show the detector gap.}
\label{fig:fig1}
\end{figure*}

\section{Analysis}  \label{analysis}

We extracted the spectra from both QSOs centered on the peak of the H$\alpha$ emission. 
For both QSOs, we extracted spectra within an aperture radius of 0.27\arcsec, following \citet[see Sect.~\ref{subSect:srms}]{perna_26_srms}.
The integrated aperture spectra are shown in Fig.~\ref{fig:fig1} for both QSOs, together with their three color images. The latter images were obtained by integrating the wavelengths corresponding to H$\alpha$ (red), [O\,\textsc{iii}] (green) and the continuum (blue) emission. The integrated spectra show the presence of \feii\ in both targets and evidence of strong outflows, particularly in J0224 (see Sect.~\ref{subSect:outflow}).

For both QSOs, we adopted the systemic redshift measured from the \CII\ line:  $z_{\rm [CII]}$\,=\,6.3903\,$\pm$\,0.0005 \citep{izumi2018} for J0859, and $z_{\rm [CII]}$\,=\,6.5222 $\pm$ 0.0001 (\citealt{wang_24}) for J0224. We preferred these measurements to redshifts derived from optical emission lines as \CIIshort\ traces the ISM of the host galaxy and is generally less affected by the complex kinematics of the nuclear gas and reddening effects. In particular, Fig.~\ref{fig:fig1} shows that the optical lines of the two QSOs are affected by BLR and outflow components, making their centroids less reliable tracers of the systemic velocity.

To analyze the integrated spectra, we first modeled the optical continuum and \feii\ multiplets emission; we then fitted the emission lines with the novel sRMS technique presented by \cite{perna_26_srms}. The analysis steps are described in the following subsections.


\subsection{Continuum and \feii\ subtraction} \label{subSect:Continuum}

Optical continuum emission in type-1 QSOs often exhibits a change in its slope through the UV optical spectral range, i.e., it cannot be fitted with a single power law. This feature is generally interpreted as the combined effect of intrinsic variations in the accretion-disk emission and contamination from the host galaxy at longer wavelengths (e.g., \citealt{Vandenberk_2001}). To account for this behavior, we modeled the continuum emission using a broken power-law prescription, joined at a free break wavelength, allowing the spectral index to vary between the short- and long-wavelength regimes, following \cite{loiacono_2024} and \cite {zamora_25}. We also modeled the \feii\ emission together with the continuum. For the former, we tested the models presented by \cite{veroncetty2004}, \cite{boroson_green1992}, and 
\cite{kovacevic2010}. The fitting procedure was performed by minimizing $\chi^2$, allowing the relative amplitudes of the  \feii\ emission, a global velocity shift (with respect to the systemic redshift), and a common full width at half maximum (FWHM) to vary freely. We fitted the continuum and \feii\ emission in the observed-frame wavelength ranges free of other prominent emission lines.


For J0859, the \feii\ emission is detected only in the vicinity of H$\beta$-[O\,\textsc{iii}] region (detector 1). We modeled it with the \cite{kovacevic2010} templates (built from Gaussian components), which were preferred over the other templates according to the basis of the Bayesian information criterion (BIC, \citealt{schwarz_1978_bic}).
In the case of the continuum, we obtained a spectral index of $\alpha_1 = -1.40 \pm 0.05$ at wavelengths shorter than the observed-frame break wavelength ($\lambda_{\rm break}^{\rm obs} = 4.21\,$\,$\rm \mu$m),  
and a spectral index of $\alpha_2 = 0.30 \pm 0.04$ at longer wavelengths, consistent within the uncertainties with the spectral indices of the mean composite QSO spectrum from the Sloan Digital Sky Survey (SDSS; \citealt{Vandenberk_2001}), which is representative for the general population of optically-selected QSOs. 

J0224 shows complex iron emission, both in the vicinity of H$\beta$-[O\,\textsc{iii}] region (detector 1) and the H$\alpha$-[N\,\textsc{ii}] region (detector 2). 
Therefore, for this QSO, we considered different approaches involving multiple iron components. The best results in terms of the BIC were found by fitting the iron emission in detector 1 with the templates from \cite{kovacevic2010}, including both broad and narrow components. 
However, this template does not extend to the H$\alpha$ wavelengths, thus we used \cite{veroncetty2004} template to fit the emission in detector 2. 
The continuum is characterized by $\alpha_1 = -2.07 \pm 0.01$ and $\alpha_2 = -1.21 \pm 0.01$,
and an observed-frame break wavelength of $\lambda_{\rm brk}^{\rm obs} = 4.28\,$ $\mu$m (see Fig.~\ref{fig:fig4} and ~\ref{fig:fig4_j0859}). The continuum and iron emission were subtracted before fitting the emission lines (see Sect.~\ref{subSect:srms}).



\begin{figure*}
\centering
\includegraphics[width=0.97\textwidth]{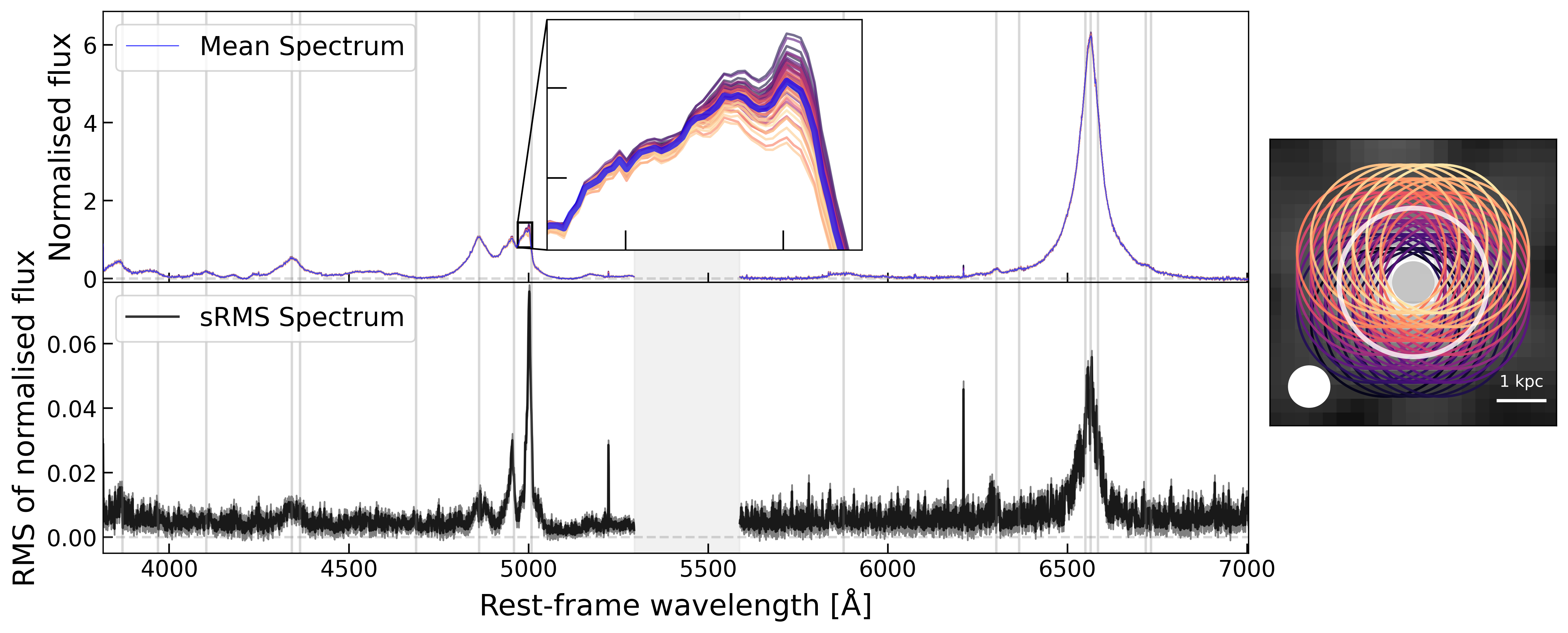}
\caption{Mean and sRMS spectra of J0224. Top left panel: normalised and continuum-subtracted spectra extracted from the different apertures shown in the right panel, each represented by a different color. The blue line represents the mean of all the integrated spectra. Bottom left panel: sRMS spectrum obtained as explained in Sect.~\ref{subSect:srms}. Vertical lines show the main emission lines, while the gray band shows the detector gap. Right panel: J0224 white light image. The solid white line indicates the reference aperture centered on the QSO, with a radius of r$_{\rm ap}$\,=\, 3.5\,$\sigma$$_{\rm PSF}$\,=\,0.27\arcsec (as in Fig~\ref{fig:fig1}); the colored circles represent the individual extraction regions used to construct the sRMS spectrum. The filled white circle represents the PSF.}
\label{fig:fig2}
\end{figure*}

\begin{figure*}
\centering
\includegraphics[width=0.97\textwidth]{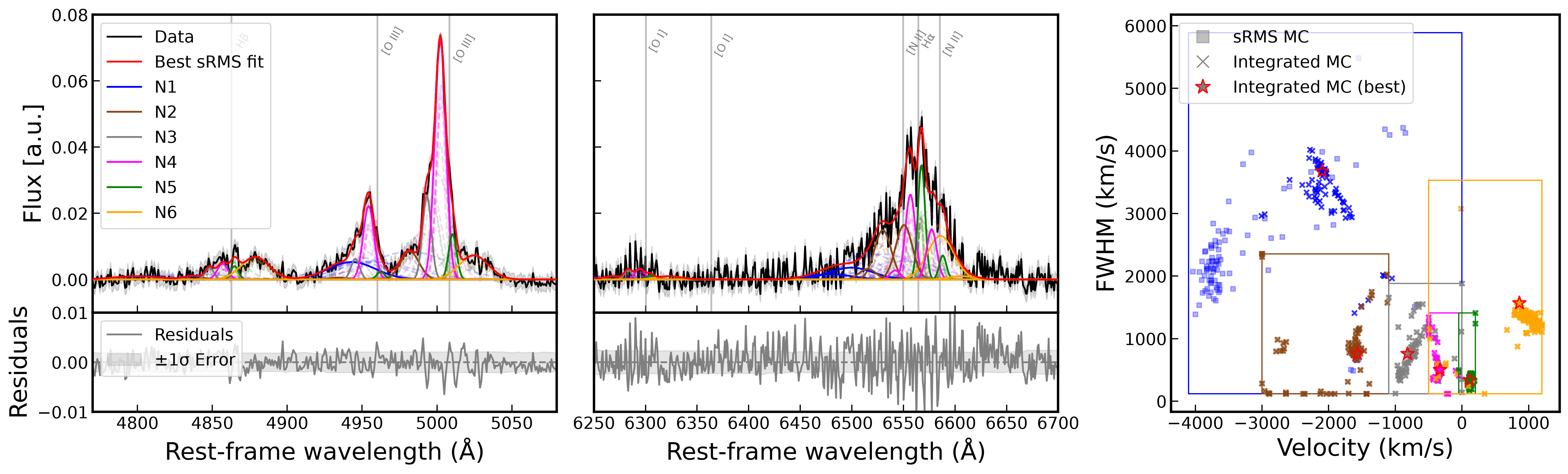}
\caption{Fitting results of the sRMS spectrum for J0224. The left panel shows the H$\beta$-[O\,\textsc{iii}] region, while the middle panel shows the [O\,\textsc{i}]-H$\alpha$-[N\,\textsc{ii}] region. The sRMS spectrum is represented in black. The best fit is shown in red. The six different line components are color coded according to the legend. The best fit is represented by a solid line, while, for clarity, only five randomly selected MC trials (out of the total of 100) are shown as dashed lines. The lower panels show the corresponding residuals and the 1$\sigma$ error. Right panel: velocity offset versus FWHM for the six Gaussian kinematic components. Squares and crosses represent the results from the sRMS and integrated-spectrum MC trials, respectively. The red open stars indicate the optimal best-fit parameters (i.e., lowest $\chi^2$) for each narrow component of the integrated spectrum. Component N1, represented in blue, is poorly constrained and does not converge to a well-defined region of the plane. Therefore, an alternative N1 component is introduced with both velocity and FWHM free for the integrated spectrum (see Fig.~\ref{fig:fig4}). For the five well-constrained sRMS components, i.e., all except N1, the velocities and FWHM values are fixed in the integrated-spectrum modeling; thus, the corresponding squares and crosses overlap. }
\label{fig:RMS_j0224}
\end{figure*}

\begin{figure*}
\centering
\includegraphics[width=0.97\textwidth]{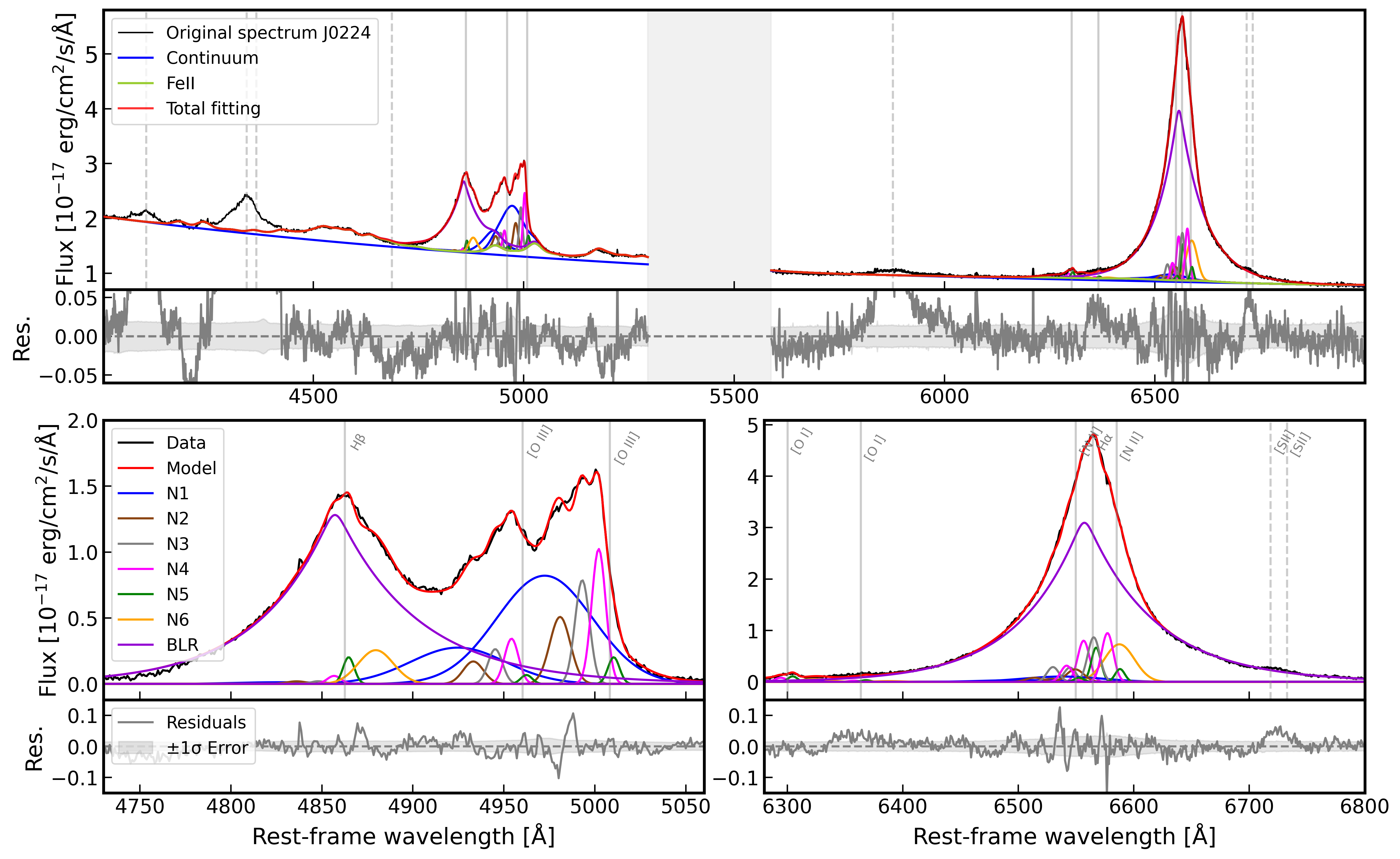}
\caption{Fitting of the 
integrated spectrum of J0224. Top panel: fitting results for the continuum (blue line) and iron emission (green line) together with the emission lines in the integrated spectrum of J0224, showing the narrow and broad line components. The observed spectrum extracted from an aperture of radius 0.27\arcsec\ centered on the QSO is shown in black (same as in Fig.~\ref{fig:fig1}). The solid red line represents the total fit. The residuals of the fitting are shown in the bottom panel. Lower panel: the continuum- and \feii- subtracted spectrum is shown in black. The left panels show the H$\beta$–[O\,\textsc{iii}] region, while the right panels show the [O\,\textsc{i}]-H$\alpha$–[N\,\textsc{ii}] region. The red line represents the total model. The individual component models are color coded according to the legend, following Fig.~\ref{fig:RMS_j0224}. The BLR is shown in violet. Solid (dashed) vertical lines mark the positions, at the systemic redshift, of the emission lines that are (are not) included in the fit. The residuals of the fitting are shown in the lower panels.}
\label{fig:fig4}
\end{figure*}

\subsection{Emission line fitting with the sRMS technique} \label{subSect:srms}
The continuum- and iron-subtracted spectra show a rich set of nebular emission lines, from [Ne\,\textsc{iii}] $\lambda3343$ to [SII]$\lambda6731$, including H$\beta$, [O\,\textsc{iii}] $\lambda\lambda4959,5007$, [O\,\textsc{i}]$\lambda\lambda6300,6365$, H$\alpha$ and [N\,\textsc{ii}] $\lambda\lambda6548,6583$. 
The observed emission-line profiles consist of multiple components. Narrow emission may arise from gas in the NLR that is photoionized by the AGN and possibly, by shocks, as well as from gas throughout the extended host galaxy that is photoionized by star formation (SF). In addition, the broad emission lines H$\beta$ and H$\alpha$ originate in the BLR. 

The simultaneous fitting of these components often leads to significant degeneracies, particularly in the decomposition of the H$\beta$ and  H$\alpha$ profiles. Thus, to mitigate this problem, we employ the sRMS technique, an independent approach for identifying and characterizing the narrow emission in bright QSOs observed in IFS mode (\citealp{perna_26_srms}). The primary aim of this method is to remove degeneracies between unresolved and off-centered and/or weakly resolved emission components that are blended in the PSF-integrated spectra. In particular, the sRMS technique is used to extract kinematic information from the spatially varying emission, which is then employed to model the integrated spectrum.

The sRMS technique is based on the analysis of individual spectra extracted from partially overlapping circular apertures covering the QSO 
(see right panel in Fig.~\ref{fig:fig2}). The spectra are continuum-subtracted and normalized to the median continuum flux measured in a line-free window. From these spectra, we compute a mean spectrum and derive the root mean square spectrum (hereafter sRMS spectrum), which traces the wavelength-dependent variability around the mean. Since the sRMS spectrum is insensitive to spatially constant components, emission from unresolved nuclear regions, such as the BLR, does not contribute, while spatially varying components, such as the NLR, are emphasized. The sRMS spectrum therefore provides a powerful way to isolate spatially extended and off-nuclear emission without relying on assumptions associated with traditional line-fitting approaches (e.g., Balmer line-profile shape, continuum level, or iron emission modeling).

Our analysis strategy is as follows. For each QSO, we first derived the sRMS spectrum by extracting spectra from different apertures covering the active nucleus. These apertures have a radius of r$_{\rm ap}$ = 3.5$\sigma_{\rm PSF}$ = 0.27\arcsec, where $\sigma_{\rm PSF}$ is the width of the PSF, assuming that it can be approximated by a two-dimensional Gaussian, and share a common region of r$_{\rm com}$~=~1$\sigma_{\rm PSF}$ ($\sigma_{\rm PSF} \sim 0.08$\arcsec; \citealt{jones_lrd_2026}). The parameters for the procedure (i.e., r$_{\rm ap}$ and r$_{\rm com}$) 
were selected through simulations to optimize the contrast between spatially varying narrow-line emission and the unresolved nuclear component, as described in \cite{perna_26_srms}. 
We present the sRMS spectra in Fig.~\ref{fig:fig2} (J0224) and Fig.~\ref{fig:fig2_j0859} (J0859).

Since the sRMS spectrum is positive by construction, it has a non-zero floor (the base-level) that must be removed before fitting. We estimate this level by fitting a polynomial to the line-free spectral channels and subtract it from the sRMS spectrum. We then modeled the main emission lines (H$\beta$, [O\,\textsc{iii}], H$\alpha$, and [N\,\textsc{ii}], with the addition of [O\,\textsc{i}] only for J0224)  with multiple Gaussian components, and explored their parameter space independently of any prior modeling of the integrated spectrum, tying all emission lines to have the same intrinsic FWHM and velocity offset, for each individual Gaussian component separately. 
Since the two lines in each of the [O\,\textsc{iii}], [O\,\textsc{i}] and [N\,\textsc{ii}] doublets originate from the same upper energy level, their flux ratios are fixed by their Einstein coefficients 
\citep{Osterbrock+Ferland+06}. We account for the effect of the base-level subtraction, which slightly alters the line ratios and widths: the theoretical doublet ratios were imposed on the amplitudes before subtraction, and the fitted FWHMs were corrected using the amplitudes (see Appendix D of \citealt{perna_26_srms}). 

The sRMS spectrum of each target was initially fitted with a single Gaussian component, and additional Gaussian components were introduced only when statistically justified by a decrease in the BIC ($\Delta$BIC~<~--10). In this way, the sRMS analysis yields robust constraints on the kinematics of the spatially resolved narrow-line emission. The sRMS spectrum reveals multiple distinct peaks and substructures that are not easily identified in the integrated spectrum. This highlights the complexity of the line profiles and supports the need for multi-component Gaussian fitting to properly characterize the spectral emission. In the case of J0859, we used three components (hereafter N1, N2, and N3, Fig.~\ref{fig:RMS_j0859}), whereas for J0224 we used six components (hereafter N1, N2, N3, N4, N5 and N6, Fig.~\ref{fig:RMS_j0224}).

The kinematic decomposition of the sRMS spectra was then used to constrain the fit of the spatially integrated QSO spectra. We simultaneously fitted the continuum- and Fe\,\textsc{ii}-subtracted integrated spectra, including the BLR components, with the velocities and FWHMs of the narrow components fixed to the values derived from the sRMS analysis. The only exception is component N1, which is poorly constrained in the sRMS spectra (does not converge to a well-defined region of the velocity-FWHM plane) and whose velocity and FWHM were therefore left free, within the same parameter boundaries as in the sRMS analysis, in the integrated-spectrum fit for both QSOs (see Fig.~\ref{fig:RMS_j0224}). The line amplitudes from the sRMS fit were not used as constraints, since they trace spatial variations rather than the total line fluxes. The broad H$\beta$ and H$\alpha$ components were modeled with a broken power law convolved with a Gaussian profile \citep{nagao_2006}, as neither Gaussian nor Lorentzian profiles reproduced the observed line shapes. The slopes of the red and blue wings were fitted simultaneously for both lines, assuming that the two BLR components share the same velocity shift and velocity dispersion.

To identify the best-fitting solution and estimate the parameter uncertainties of both the sRMS and integrated spectrum, we performed 100 Monte Carlo (MC) realizations. In each realization, Gaussian noise was added to the observed spectrum according to its measured uncertainties, and the perturbed spectrum was fitted with the same model, preserving all parameter ties, bounds, and constraints on the narrow-component kinematics described above. We adopted the realization with the lowest $\chi^2$ as the best-fitting model, and derived the uncertainties from the distribution of the fitted parameters, taking the 16th and 84th percentiles as the lower and upper bounds. The sRMS fits and the distributions of the MC velocity and FWHM values are shown in Fig.~\ref{fig:RMS_j0224}, and the integrated-spectrum fit in Fig.~\ref{fig:fig4} (Figs.~\ref{fig:RMS_j0859} and \ref{fig:fig4_j0859} for J0859). Fixing the narrow-line kinematics with the sRMS reduces the degeneracy between spatially resolved and unresolved narrow and broad components in the integrated spectra (see the right panel of Fig.~6 in \citealt{perna_26_srms}). The sRMS technique thus plays a central role in separating nuclear from off-nuclear emission and provides a physically motivated framework for the spectral decomposition of the NLR components.


\subsection{QSO subtraction} \label{subSect:qso_subtraction}

To investigate the properties of our QSO-host galaxy systems, we decomposed the observed emission into its individual components: the bright, unresolved emission from the QSO, and the spatially extended emission from the host galaxy. The main goal was to remove the bright, unresolved emission from the QSO, thereby isolating the narrow-line emission. 


Following \cite{Marshall_2023}, we subtracted the unresolved QSO emission using the \textit{QSO-template subtraction} method. The first steps were to subtract the background and the continuum. We then identified the QSO position by selecting the brightest spaxel and constructed a spatial mask encompassing the unresolved BLR emission, defined from the S/N of the broad-line wings. To separate the QSO and host-galaxy contributions, we used the {\sc QDeblend3D} software (\citealt{huseman_2013, huseman_2014}).

This code uses the spectrum of the nucleus as the reference template for PSF reconstruction and subtraction. This can be the spectrum of the central spaxel or integrated over several spaxels around the QSO, or a best-fit spectral model. In this work, we adopted an integrated spectrum over a $5\times5$ spaxel as the reference template. For each spaxel, this template was rescaled by the flux of the BLR emission as measured in the line wings of H$\alpha$ and H$\beta$, in windows free from narrow-line and outflow contributions. Under the assumption that the host-galaxy contribution to the reference template is negligible, this procedure subtracts both the broad and narrow unresolved emission components associated with the QSO. A detailed description of this method is provided by \cite{Marshall_2023,Marshall_2024}.



We show examples of single-spaxel spectra obtained after subtracting the PSF models in Fig.~\ref{fig:blr_subraction}. 
We used the results of the PSF-subtracted cubes to characterize the QSO outflows (Sect.~\ref{subSect:outflow}) and to identify and characterize the line emitters (LEs) in the vicinity of both QSOs (Sect.~\ref{subSect:environment}). 

\section{Results}
\label{results}

\begin{figure}
\centering
\includegraphics[width=0.97\linewidth]{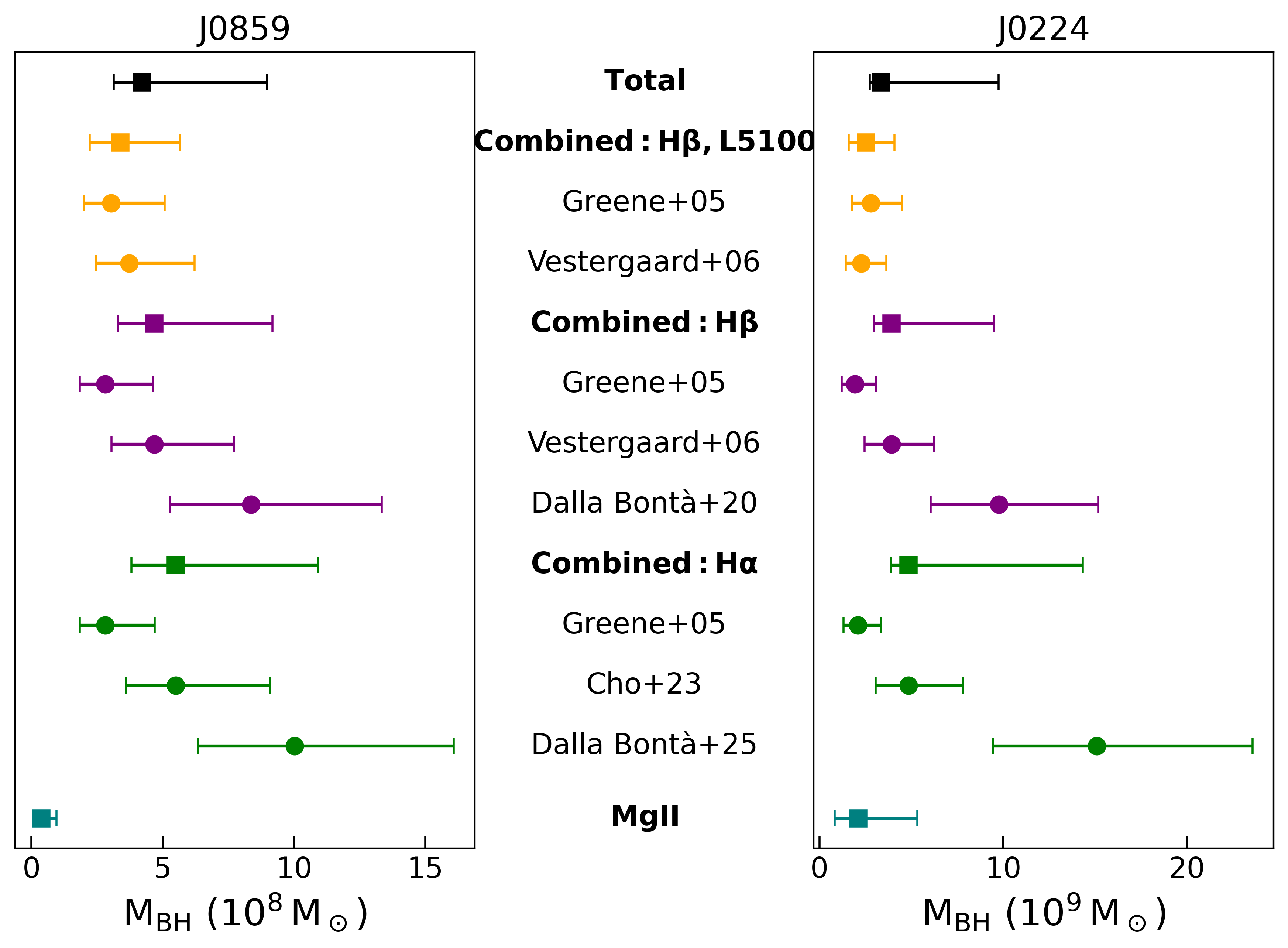}
\caption{BH mass measurements derived for J0859 and J0224 from Single Epoch mass scaling relations using the 5100\,\AA\ rest-frame continuum flux, H$\beta$ and H$\alpha$ FWHM, shown left and right respectively for J0859 and J0224. We present the results obtained with the relations presented in Eq.~(5), Eq.~(6) and Eq.~(7) of \cite{greene_ho_2005},  Eq.~(5) and Eq.~(6) of \cite{Vestergaard_2006},  Eq.~(40) of \cite{dalla_bonta_2020}, Eq.~(6) of \cite{cho_2023} and Eq.~(19) of \cite{dalla_bonta_2025}. In orange we represent the ones obtained using the 5100\,\AA\ rest-frame continuum flux and H$\beta$ and the combination of them; in purple the ones obtained with H$\beta$ and the combination of them and in green the ones obtained with H$\alpha$ and the combination of them. We also show the value of the BH mass using the Mg\,\textsc{ii} line (\citealt{onoue_2019, reed+19}). In black we show all of them combined but excluding the Mg\,\textsc{ii} measurement.}
\label{fig:mbh}
\end{figure}

\subsection{Black hole masses} \label{subSect:bhm}

In this section, we use the properties of the broad emission lines in the integrated spectra to estimate the BH mass of both QSOs. In particular, we use several commonly adopted SE virial mass scaling relations. 
These relations combine measurements of the continuum luminosity at 5100\,\AA\   or the luminosities of the broad H$\beta$ and H$\alpha$ emission lines with their FWHM (see Table~\ref{tab:quasar_properties_blr}).

The first set of relations uses the continuum luminosity at 5100\,\AA\ as a proxy for the BLR size together with the FWHM of the broad H$\beta$ component \citep{greene_ho_2005, Vestergaard_2006}. In this case, we measured the rest-frame continuum flux density at 5100\,\AA\ from the mean flux between 5080\,\AA\ and 5120\,\AA. A second approach relies exclusively on the luminosity of the broad H$\beta$ emission line combined with its FWHM \citep{greene_ho_2005, Vestergaard_2006, dalla_bonta_2020}. Finally, a third set of relations uses the luminosity of the broad H$\alpha$ emission line together with its FWHM \citep{greene_ho_2005, cho_2023, dalla_bonta_2025}. Each BH mass scaling relation has an intrinsic uncertainty of 0.4 dex (\citealt{dalla_bonta_2025}), independent of the measurement uncertainties. Following \cite{marshall25}, to obtain a more robust estimate than adding the uncertainties in quadrature, we propagate the latter through 100 MC of the emission-line fits, and then add to the $\log \rm M_{\rm BH}$ of each iteration 1000 realizations of Gaussian noise with $\sigma = 0.4$\,dex.

The broad \Ha/\Hb\ ratios we measure for J0859 and J0224 are $2.8\pm0.1$ and $3.3\pm0.1$, respectively. Since case B recombination does not necessarily hold in AGN BLRs due to their high gas densities, we compare them with the empirical distribution of broad \Ha/\Hb\ ratios in blue AGN (e.g., \citealt{dong_08,Shimizu2018}), and they lie within the range of values observed. So, our values are consistent with negligible extinction and, therefore, we do not apply any extinction correction to $\rm L_{H\alpha}$ and $ \rm L_{H\beta}$ (e.g., \citealt{ubler2023}).

In the case of J0859, we measure 
$\rm L_{5100} = (1.82 \pm 0.02)\times 10^{45}\ \mathrm{erg\ s^{-1}}$. Taking the median of the first set of BH mass estimates, based on $\rm L_{5100}$ and the H$\beta$ FWHM, we obtain ($3^{+6}_{-2}) \times 10^{8}\,\rm M_\odot$. For the H$\beta$-based relations, we obtain a median value of ($5^{+9}_{-3})\times 10^{8}\,\rm M_\odot$. For the H$\alpha$-based relations, $(6^{+10}_{-4}) \times 10^{8}\,\rm M_\odot$. Thus we obtain a total  median value $\rm M_{\rm BH}=(4.2^{+9.0}_{-3.1}) \times 10^{8}\,\rm M_\odot$. 
Regardless of the virial relations used to calculate the mass, we obtain higher BH masses than those derived in \citet{onoue_2019} from the rest-frame UV lines C\,\textsc{iv} $\lambda$1549 and Mg\,\textsc{ii} $\lambda$2798: $(0.34^{+0.04}_{-0.02}) \times 10^{8}\,\rm M_\odot$ and $(0.38^{+0.10}_{-0.18}) \times 10^{8}\,\rm M_\odot$, respectively.
Studies of QSOs at $z>6$, however, generally find reasonable agreement between H$\beta$- and Mg\,\textsc{ii}-based BH masses (e.g., \citealt{Yang+23, Marshall_2023, Bosman+23, loiacono_2024}). The discrepancy in J0859, as discussed in \cite{onoue_2019}, may arise because part of the observed Mg\,\textsc{ii} emission could originate from the NLR (see also \citealt{trefoloni_25}), 
leading to an overestimated Mg\,\textsc{ii} flux and an underestimated broad-line width. 
Since the relation to derive the BH mass scales approximately as $\rm M_{\rm BH}\propto {\rm FWHM}^{2}$, an underestimated Mg\,\textsc{ii} FWHM (FWHM$_{\rm H\alpha}$/ FWHM$_{\rm Mg\,\textsc {ii}}$\,$\approx$\,3 ) results in a BH mass that is $\sim 9$ times lower. Furthermore, since the line widths of both C\,\textsc{iv} and Mg\,\textsc{ii} are significantly smaller than those of the broad H$\beta$ and H$\alpha$ components, this raises the possibility that the BLR component is not reliably detected in the UV lines. We further discuss the nature of J0859 in Appendix~\ref{subSect:seyfert}.

For J0224, we measure 
a luminosity of $\rm L_{5100} = (3.40 \pm 0.01)\times 10^{46}\ \mathrm{erg\ s^{-1}}$. Then, for the first set of BH masses ($\rm L_{5100}$ and H$\beta$), we obtain $(3^{+4}_{-2}) \times 10^{9}\,\rm M_\odot$. The H$\beta$-based relations yield $(4^{+9}_{-3}) \times 10^{9}\,\rm M_\odot$, while the H$\alpha$-based relations yield $(5^{+13}_{-4}) \times 10^{9}\,\rm M_\odot$. Thus, the median of all these relations is $\rm M_{\rm BH}=(3.4^{+9.1}_{-2.5}) \times 10^{9}\,\rm M_\odot$. For this QSO, all of these values are compatible with the Mg\,\textsc{ii}-based BH mass of $(2.1\pm0.4) \times 10^{9}\,\rm M_\odot$ (\citealt{reed+19}). C\,\textsc{iv} is blueshifted with respect to Mg\,\textsc{ii} (by --2000 $\pm$160 \kms; \citealt{reed+19}). Therefore, we do not rely on C\,\textsc{iv}-based BH masses and instead we obtain a more reliable BH mass with Balmer lines. 

Our final BH masses, obtained by taking the median of all the Balmer-line scaling relations with equal weighting, are $\rm M_{\rm BH}=(4.2^{+9.0}_{-3.1}) \times 10^{8}\,\rm M_\odot$ for J0859 and $\rm M_{\rm BH}=(3.4^{+9.1}_{-2.5}) \times 10^{9}\,\rm M_\odot$ for J0224. We present the comparison of the BH mass estimates obtained using the different tracers for both QSOs in Fig.~\ref{fig:mbh}. 



\begin{table*}[ht]
\centering
\caption{Derived physical properties for the broad line region.}
\label{tab:quasar_properties_blr}
\begin{tabular}{lcccccccc}
\toprule
\midrule
 &
FWHM$_{H\beta}$ &
FWHM$_{H\alpha}$ &
$\rm L_{H\beta}$ &
$\rm L_{H\alpha}$ &
$\rm L_{\rm bol}$$^{(a)}$ &
$\rm M_{\rm BH}$ $^{(b)}$&
$\lambda_{\rm Edd}$$^{(b)}$ \\
&
[km~s$^{-1}$] &
[km~s$^{-1}$] &
[$10^{43}$~erg~s$^{-1}$] &
[$10^{43}$~erg~s$^{-1}$] &
[$10^{46}$~erg~s$^{-1}$] &
[$10^{8}$~$\rm M_\odot$] &
 \\
\midrule
J0859&
$3280 ^{+310}_{-210}$ &
$3270 ^{+310}_{-210}$ &
$3.4\pm0.1$ &
$ 9.5\pm0.4$ &
$1.6^{+1.6}_{-0.8}$ &
$4.2^{+9.0}_{-3.1}$&
$0.3^{+0.5}_{-0.2}$ &
 \\
J0224&
$3900 ^{+330}_{-80}$ &
$3900 ^{+330}_{-100}$ &
$58^{+3}_{-2}$ &
$188^{+6}_{-3}$ &
$17^{+17}_{-8}$ &
$34^{+91}_{-25}$&
$0.4^{+0.7}_{-0.3}$ &
 \\

\bottomrule
\end{tabular}

\tablefoot{$^{(a)}$ $\rm L_{\rm bol}$ is obtained from $\rm L_{\rm 5100}$ (see Sect.~\ref{subSect:eddington}). $^{(b)}$ Median of the BH masses obtained from the different SE relations (see Fig.~\ref{fig:mbh}).}
\end{table*}

\subsection{Bolometric luminosity and Eddington ratio} 
\label{subSect:eddington}

The Eddington luminosity is the maximum luminosity at which the outward radiation pressure on spherically accreting gas balances the inward gravitational force exerted by the BH (\citealt{eddington_1926}). The Eddington ratio is defined as the ratio of the QSO bolometric luminosity to its Eddington luminosity and provides an indication of the QSO accretion properties. To obtain the bolometric luminosity, we apply the bolometric correction from \cite{netzer19} to $\rm L_{5100}$, assuming a mean disk inclination of $\theta \approx56^\circ$\footnote{We note that type-1 QSOs are expected to be viewed on average at lower inclinations, which would reduce $\rm L_{\rm bol}$ by a factor of $\sim$1.4 (\citealt{netzer19}), i.e. $\sim$\,0.15\,dex in $\lambda_{\rm Edd}$, well within the quoted uncertainties.}.

In the case of J0859, the bolometric correction for the derived $\rm L_{5100}$ is $k_{\rm bol}=8.9$, resulting in $\rm L_{\mathrm{bol}} = (1.6 ^{+1.6}_{-0.8}) \times 10^{46}\ \mathrm{erg\ s^{-1}}$, with an intrinsic uncertainty in $k_{\rm bol}$ of 0.3\,dex. We note that this value is $\sim$\, a factor of 3 higher than the bolometric luminosity obtained using $ \rm L_{3000}$, $\rm L_{\mathrm{bol}} = (5.3 \pm 0.5) \times 10^{45}\ \mathrm{erg\ s^{-1}}$ (\citealt{onoue_2019}). Applying the inclination correction discussed above, would reduce our $\rm L_{\rm bol}$ by a factor of $\sim$\,1.4, lowering the difference to a factor of $\sim$\,2. Using the BH mass derived in the previous section, and our $\rm L_{\mathrm{bol}}$ measurement,
we calculate an Eddington 
ratio of $\lambda_{\mathrm{Edd}} = 0.3^{+0.5}_{-0.2} $, indicating that the QSO is accreting at a moderate fraction of the Eddington limit. 

In the case of J0224, the bolometric correction for the derived $\rm L_{5100}$ is $k_{\rm bol}=5.0$, resulting in $\rm L_{\mathrm{bol}} = (1.7 ^{+1.7}_{-0.8}) \times 10^{47}\ \mathrm{erg\ s^{-1}}$. This value is lower than that obtained by \cite{reed+19}, $\rm L_{\mathrm{bol}} = (3.13 \pm0.04) \times 10^{47} \mathrm{erg\ s^{-1}}$ (their quoted uncertainty does not account for the bolometric correction uncertainty) who used $k_{\rm bol}$\,=\,5.15 for $\rm L_{3000}$ (\citealt{shen_08}). In this case, the overestimation in the bolometric correction may also overestimate the bolometric luminosity, considering that the recalibrated $k_{\rm bol}$ for $ \rm L_{3000}$ from \cite{saccheo_2025} gives $k_{\rm bol}$\,=\,3.3.
Our value, however, is also lower than that obtained with SED fitting by \cite{saccheo_2025}, of $\rm L_{\mathrm{bol}} = (2.95 \pm0.34) \times 10^{47}\ \mathrm{erg\ s^{-1}}$.
Using our $\rm L_{\mathrm{bol}}$, we obtain an Eddington ratio of $\lambda_{\mathrm{Edd}} = 0.4^{+0.7}_{-0.3} $.

\begin{figure}
\centering
\includegraphics[width=0.97\linewidth]{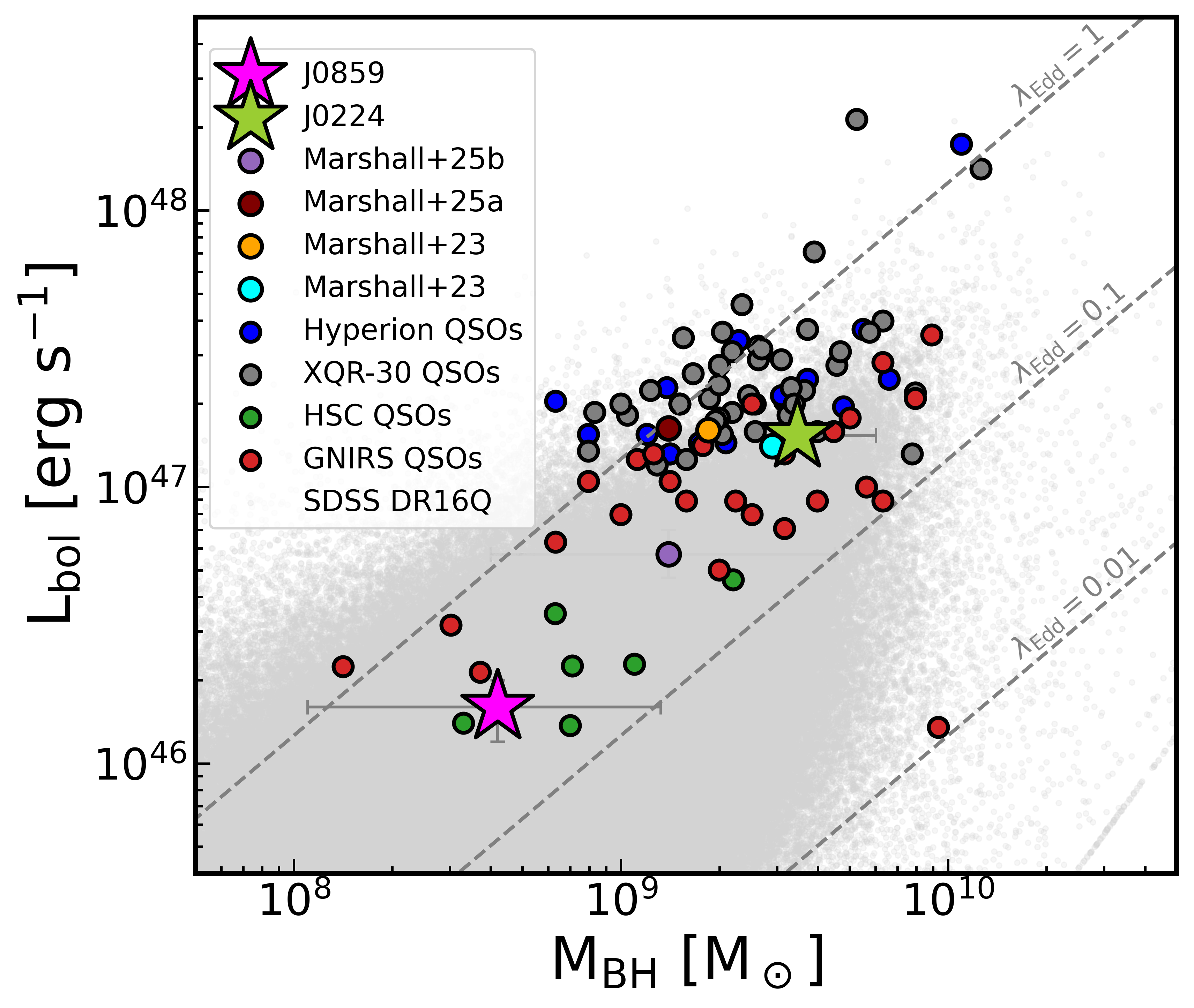}
\caption{BH mass -- bolometric luminosity diagram. The large magenta and green stars represent J0859 and J0224, respectively.  The dashed gray lines represent the lines of constant $\lambda_{\rm Edd}$. We also represent the high redshift QSOs studied in \citet{Marshall_2023, Marshall_2024, marshall25}. In the above mentioned QSOs, the bolometric luminosity is obtained with the luminosity at 5100$\AA$ and the BH mass is the mean of the values obtained with the SE BH mass estimators from H$\alpha$ and H$\beta$. We also represent the sample of QSOs at $z>6$, HYPERION (\citealt{Zappacosta23}), XQR-30 (\citealt{Mazzucchelli23}), HSC QSOs, excluding J0859 (\citealt{onoue_2019, matsuoka19}), and GEMINI/GNIRS QSOs (\citealt{shen19}); for all of them, $\rm L_{\rm bol}$ is obtained from $\rm L_{\rm 3000}$ and the BH mass from Mg\,\textsc{ii}. For comparison, we also include the QSOs from $z\approx0.1$\,--\,6 from SDSS (DR16). Their bolometric luminosities are estimated from the rest-frame monochromatic continuum luminosities at 5100\,\AA, 3000\,\AA, or 1350\,\AA, while their BH masses are estimated from C\,\textsc{iv}, Mg\,\textsc{ii}, H$\beta$, depending on the redshift (\citealt{wu22}). In all cases, the bolometric corrections  ($k_{\rm bol}$) are those adopted in the respective papers cited above.
}
\label{fig:mbh_LBOL}
\end{figure}

As shown in Fig.~\ref{fig:mbh_LBOL}, J0859 and J0224 occupy different regions of the BH mass-bolometric luminosity diagram. J0224 is located in the region at high BH masses and $\rm L_{\mathrm{bol}}$ populated by other $z>6$ QSOs from the HYPERION (\citealt{Zappacosta23}) and XQR-30 (\citealt{Mazzucchelli23}) samples, as well as by the individual QSOs studied by \citet{Marshall_2023, marshall25, Marshall_2024}. By contrast, J0859 appears to be offset towards lower BH masses and bolometric luminosities, 
in the region populated by QSOs at $z\approx0.1-6$ from the SDSS Data Release 16 quasar catalog (\citealt{wu22}), and it is closer to a few other low-luminosity $z>6$ QSOs reported to date (\citealt{matsuoka19, shen19}).


\subsection{Outflow characterization} \label{subSect:outflow}

\begin{figure}
\centering
\includegraphics[width=0.97\linewidth]{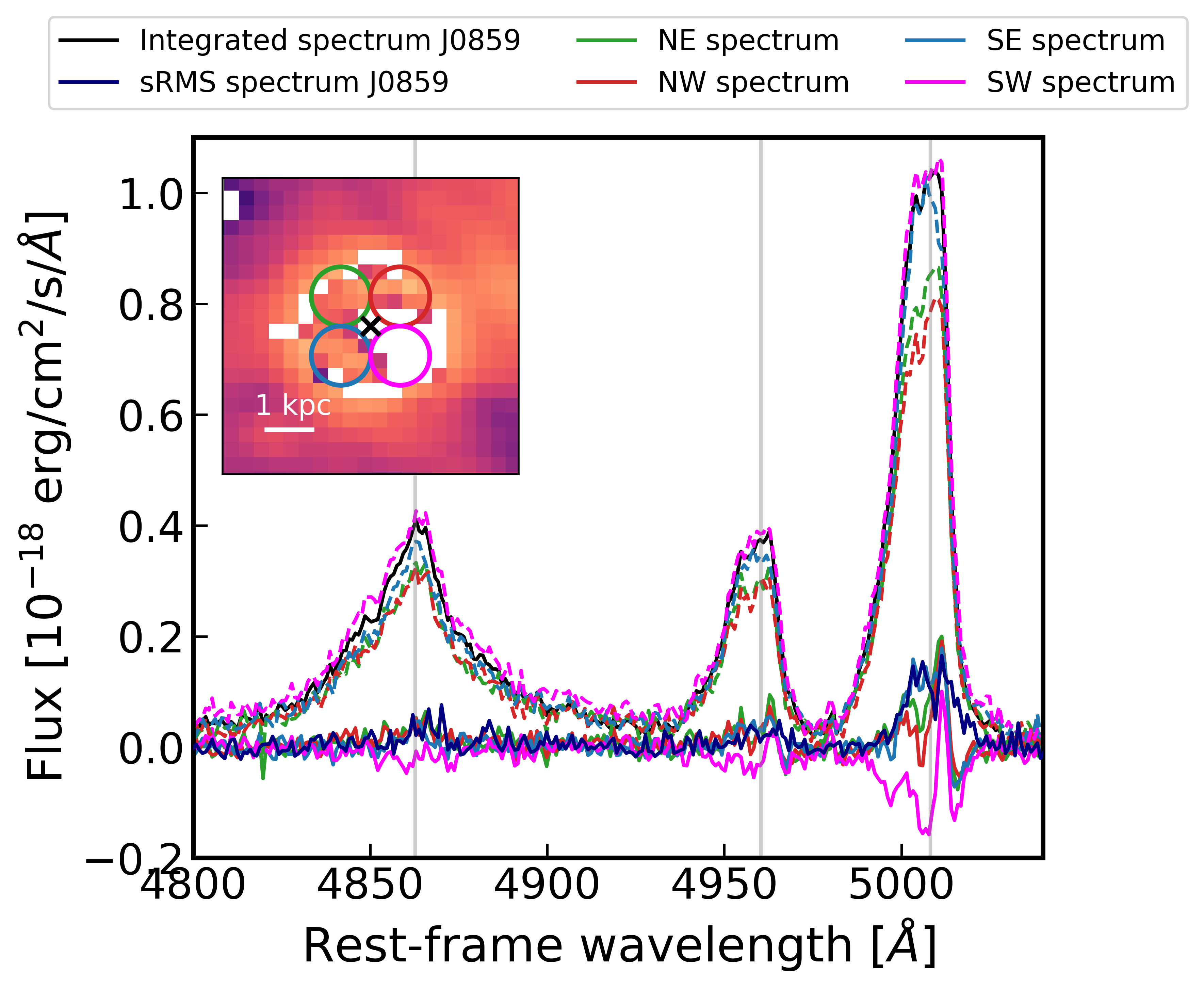}
\includegraphics[width=0.97\linewidth]{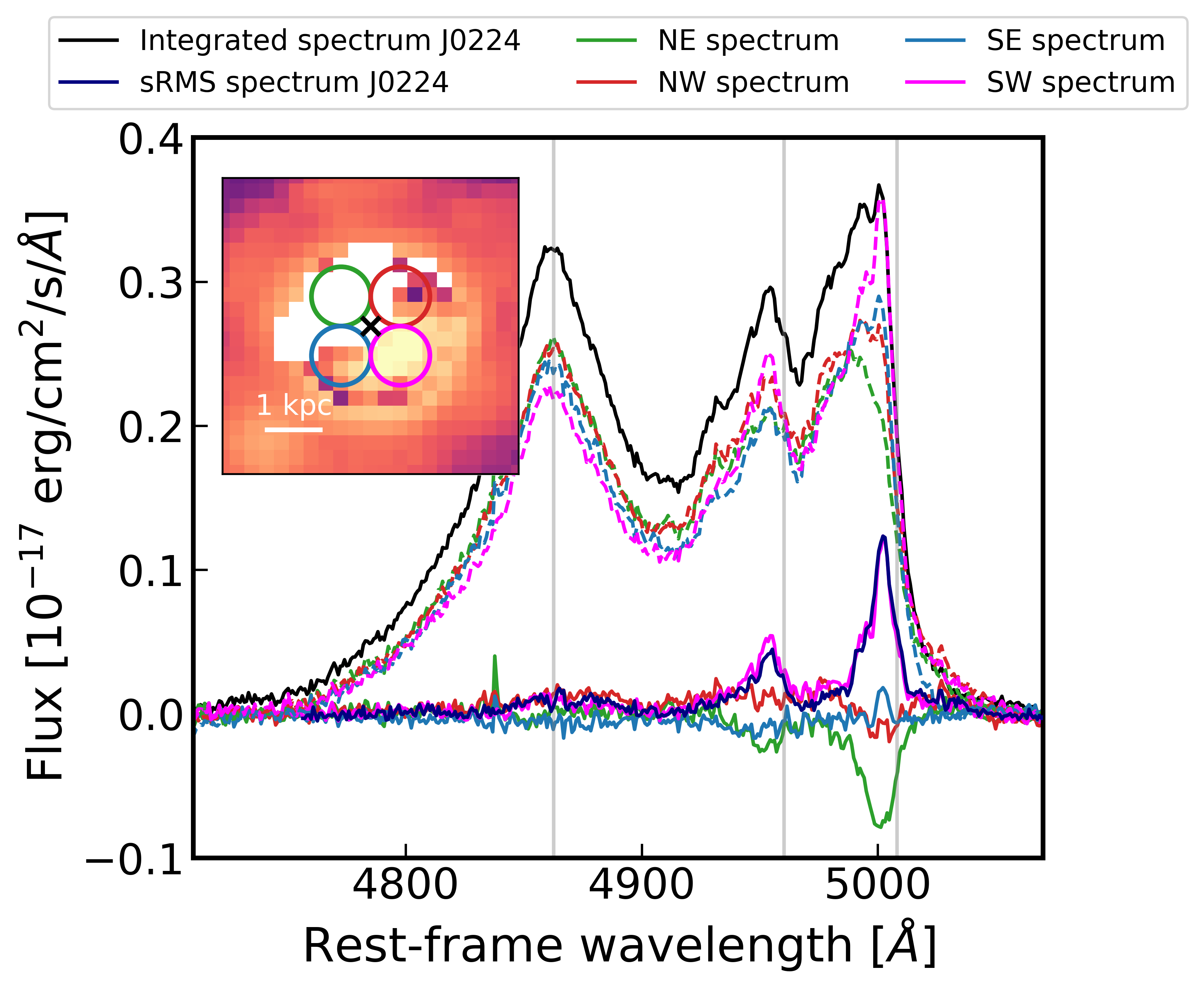}
\caption{Comparison of the \Hb-\oiii\ region of the integrated spectra before and after the QSO subtraction for J0859 (top) and J0224 (bottom panel). For both QSOs, the green, blue, red and pink solid lines represent the spectra extracted from the four different apertures of radius 0.1\arcsec\ after the PSF subtraction. The dashed lines in the matching colors represent the spectra from the same apertures before the PSF subtraction. The black line shows the integrated spectrum over an extraction aperture of radius 0.27\arcsec\ (as shown in Fig.~\ref{fig:fig1}) and scaled to the peak of the SW (magenta) spectrum, for visual purposes. The dark blue line represents the sRMS spectrum, scaled to the peak of the SE (blue), for J0859, and to the peak of the SW aperture for J0224, for a better comparison. The inset shows the PSF-subtracted \oiii\ flux distribution, with the black cross marking the QSO position. The gray vertical lines show the position of the \Hb\ and \oiii\ doublets at the \CIIshort\ QSO redshift.
}
\label{fig:outflow_j0859}
\end{figure}

Our modeling of the integrated spectra shows the clear detections of warm ionized outflows in both QSOs J0859 and J0224, as traced by broad (FWHM $\geq$ 800 \kms) kinematic components in [O\,\textsc{iii}], H$\beta$, H$\alpha$ and [N\,\textsc{ii}] (N1 and N2 for J0859, and N1, N2, N3 and N6 for J0224). In both sources, the outflow is modeled using a combination of Gaussians. 

To investigate the spatial distribution of the ionized outflow, we extracted spectra from four apertures of radius 0.1\arcsec\ placed around the nucleus, north-east (NE), north-west (NW), south-east (SE) and south-west (SW) in the PSF-subtracted cubes (see Fig.~\ref{fig:outflow_j0859} and Sect.~\ref{subSect:qso_subtraction}). These apertures sample the region within $\sim1$\,kpc of the nuclei. 
For both QSOs, we also inspected the cubes at larger distances from the nuclei and found no significant outflow emission there, which justifies restricting the extraction to that area. In each case, we compared the PSF-subtracted spectra with those from the same apertures in the original cubes, and with the sRMS spectra obtained in Sect.~\ref{subSect:srms}. We focus on \oiii\ to trace the outflow because 
it is free from BLR contribution, whereas \Hb\ and \Ha\ are blended with the broad-line emission, thus having more degeneracies; moreover, \Ha\ is less sensitive to AGN-driven outflows (e.g., \citealt{tozzi_21}). 

For J0859, the broad component is detected in the SE and NE at $7\sigma$, and in the NW at $3\sigma$. In the SW region (magenta circle in Fig.~\ref{fig:outflow_j0859}) the PSF subtraction results in an oversubtraction in the vicinity of the \oiii\ profiles. For the three apertures with a detected broad component, we fit it with one Gaussian component and compute the outflow velocity as $\rm v_{\rm out}=\max(|v_{10}|,|v_{90}|)$, where $\rm v_{10}$ and $\rm v_{90}$ are the velocities enclosing 10\% and 90\% of the cumulative flux of the best-fit of the broad \oiii\ profile, measured relative to the systemic velocity (e.g., \citealt{tozzi_24}), defined from the \CIIshort\ (see Sect.~\ref{analysis}). We measure $\rm v_{\rm out}\approx 300$~\kms\ for the NE and SE regions and $\rm v_{\rm out}\approx 400$~\kms\ for the NW. This value is lower than that of the reconstructed velocity line profile of the outflow in the non PSF-subtracted integrated spectrum, $\rm v_{\rm out}=770^{+8}_{-10}$~\kms.  
The sRMS spectrum also reveals spatially varying emission in \oiii\ (and \Hb) at a level comparable to the residuals of the PSF subtraction spectra, which highlights the complementary role of the sRMS technique in identifying faint emission associated in proximity to the QSO. 
In particular, the sRMS spectrum profile resembles that of the SE aperture. 
The asymmetry of the \oiii\ spatial distribution, together with the blue wings in the spectra extracted from the PSF-subtracted cube and in the sRMS spectrum, hint at an extended outflow in the eastern direction, although it remains confined within $\sim1$\,kpc of the QSO. We therefore adopt a radius of 1~kpc for the outflow energetics calculations, also motivated by the typical sizes measured for QSO-driven outflows at similar redshifts (e.g., \citealt{zamora_25}).



For J0224, we applied the same four-aperture extraction to the PSF-subtracted cube (see Fig.~\ref{fig:outflow_j0859}, bottom panel). In this case, the broad component is more robustly detected in the SW aperture (magenta in Fig.~\ref{fig:outflow_j0859}) and weaker in the SE and not present in the NW aperture. This indicates that the outflow is at least partly spatially resolved and extends up to $\sim 1~$kpc preferentially in the S direction. 
Also, the agreement of the SW spectra with the sRMS spectrum favors this scenario (see also Fig.~7 in \citealt{perna_26_srms}). In the SW spectrum the outflow velocity is $\approx 700$ \kms, lower than the integrated outflow velocity $\rm v_{\rm out}= 3900 ^{+200}_{-300}$ \kms. In the NE aperture, the QSO-subtracted spectrum shows a flux deficit; the integrated spectrum before QSO subtraction from the same aperture does not show narrow host-galaxy emission either, present in the integrated spectrum of radius 0.27\arcsec, so this reflects a real lack of flux and not over-subtraction. For simplicity, we assumed also for J0224 an outflow extension of 1~kpc. 


We compute the outflow energetics from the spatially integrated spectra from the non PSF-subtracted cube (extracted within a radius of 0.27\arcsec) rather than from individual apertures. In fact, as previously shown, the outflow is marginally resolved in the data cubes. Moreover, the integrated spectra enclose all the detected outflow emission and provide the highest S/N for the broad component.
First, we compute the outflow masses following \cite{carniani_15}, assuming an electron temperature $\rm T_e = 10^{4}~\mathrm{K}$, a uniform electron density $\rm n_e = 500~\mathrm{cm^{-3}}$, 
and a solar oxygen abundance. 
The ionized mass outflow rate is computed as $\rm \dot{M}_{\rm out} = (M_{\rm out} v_{\rm out})/R_{\rm out}$, assuming a constant mass outflow rate in time (\citealt{lutz_2020}). The kinetic power of the outflow is given by $\rm \dot{E}_{\rm kin} = 1/2\,\dot{M}_{\rm out}\,v_{\rm out}^{2}$ and the momentum rate by $\rm \dot{P}_{\rm out} = \dot{M}_{\rm out} v_{\rm out}$. Uncertainties are estimated with the results from the MC fitting of the integrated spectra. These account only for the statistical uncertainties of the fit; we do not include the systematic uncertainties associated with the electron density, outflow history and geometry.

In the case of J0859, the outflow is traced by two Gaussian components (N1 and N2; see Fig.~\ref{fig:fig4_j0859}), which are broad (FWHM\,$\geq$\,800\,\kms). 
To compute the outflow properties, we use the integrated spectrum outflow velocity, $\rm v_{\rm out}=770^{+8}_{-10}$~\kms.  For [O\,\textsc{iii}] we obtain $\rm \dot M_{out} = 25 \pm 1\,  \rm M_\odot$~yr$^{-1}$ and 
$\rm \dot{E}_{\rm kin} = (4.7 \pm0.2)\times 10^{42}~\mathrm{erg\,s^{-1}}$, corresponding to $0.03\%$ of L$_{\rm bol}$. Following the same procedure, we calculate the outflow mass, the ionized mass outflow rate and the kinetic power for H$\beta$, but using the outflow velocity traced with \oiii\ (\citealt{marshall25}). We derive $\rm \dot M_{out} =(150\pm40)\, M_\odot$~yr$^{-1}$ and $\rm \dot{E}_{\rm kin} = (2.9\pm0.4) \times 10^{43}~\mathrm{erg\,s^{-1}}$, corresponding to $0.18\%$ of $\rm L_{\rm bol}$. As already known (e.g., \citealt{perna_2015, Marshall_2023}), H$\beta$ gives a larger outflow mass, and derived quantities, than [O\,\textsc{iii}] due to the ionization structure of NLR clouds, with [O\,\textsc{iii}] tracing only a small portion of each cloud. Overall, the outflow is relatively weak in terms of kinetic coupling efficiency with the AGN bolometric output. In the available data there is no evidence for molecular outflow, since \CIIshort\ line profiles do not show broad components suggestive of outflows, probably because the observations are not deep enough (\citealt{langan_26}) or because they are not taken in the optimal ALMA configuration (e.g., \citealt{bischetti_25}).

In the case of J0224 the outflow is traced by four Gaussian components (N1, N2, N3 and N6; see Fig.~\ref{fig:fig4}), which are both broad (FWHM\,$\geq$\,800\,\kms) and velocity-shifted ($\Delta$ \,$>$\,400\,\kms) with respect to the \CIIshort\ systemic velocity. Taking the integrated outflow velocity $\rm v_{\rm out}= 3900 ^{+200}_{-300}$ \kms, for [O\,\textsc{iii}] we obtain $\rm \dot M_{out} = (11\pm1) \times 10^2\, \rm M_\odot$~yr$^{-1}$ and $\rm \dot{E}_{\rm kin} = (5.2 ^{+0.6}_{-0.8})\times 10^{45}~\mathrm{erg\,s^{-1}}$, corresponding to $3.1\%$ of L$_{\rm bol}$. Following the same procedure, we calculate the outflow energetics for H$\beta$, deriving $\rm \dot M_{out} = 2550^{+750}_{-1520}  M_\odot$~yr$^{-1}$ and  $\rm \dot{E}_{\rm kin} = (12 ^{+4}_{-5}) \times 10^{45}~\mathrm{erg\,s^{-1}}$, corresponding to $7.1\%$ of $\rm L_{\rm bol}$. 
We report all outflow measurements in Table~\ref{tab:outflow_characterization}.

Finally, we note that the outflow energetics estimated here account only for the ionized phase of the outflow, and therefore should be regarded as lower limits to the total outflow budget. Multi-phase observations of luminous QSOs show that the ionized component can account for a small fraction of the outflow total energy, with ionized outflow rates even one order of magnitude lower than the molecular phase (e.g., \citealt{cresci_23, travascio_24}).

\begin{table*}
\centering
\caption{Properties of the outflows for both QSOs, measured from H$\beta$ and [O\,\textsc{iii}] in the integrated QSO spectrum.}
\begin{tabular}{llllllll}
\toprule
\midrule

 &$\rm v_{out}$  
 &$\rm L_{out}$
 &$\rm M_{out}$
 &$\rm \dot M_{out}$ 
 &$\rm \dot{E}_{out}$
 &$\rm \dot{P}_{out}$
 &$\rm \dot{E}_{out}$/ L$_{\rm bol}$ 
 \\
 &[km s$^{-1}$] 
 &[$10^{43}$\,erg~s$^{-1}$] 
 &[$10^{7}\, \rm M_\odot$]
 &[$\, \rm M_\odot$~yr$^{-1}$] 

 &[$10^{43}$\,erg~s$^{-1}$]
 &[$10^{35}$\,dyn]
 & [\%]
  \\
\midrule
J0859$_{\rm out,H\beta}$&

$-$ &$1.1\pm0.1$&$19\pm2$&$150\pm40$&$2.9\pm0.4$&$7\pm4$&0.18\\

J0859$_{\rm out,[OIII]}$&$770^{+8}_{-10}$ &$4.0\pm0.1$&$3.1\pm0.1$&$25\pm1$&$0.47\pm0.02$&$1.2\pm0.5$&0.03\\

J0224$_{\rm out,H\beta}$& 

$-$&$3.8^{+1.2}_{-2.1}$&$64\pm3$&$2550^{+750}_{-1520}$&$1200^{+370}_{-450}$&$620^{+190}_{-320}$
&7.1\\

J0224$_\mathrm{out,[OIII]}$ &$3900^{+200}_{-300}$&$35\pm2$&$28.1\pm0.2$&$1100^{+60}_{-110}$&$522^{+62}_{-83}$&$270\pm26$
&3.1\\
\bottomrule
\label{tab:outflow_characterization}
\end{tabular}
\tablefoot{These calculations assume an outflow radius of $\rm R_{\rm out} = 1.0 \pm 0.1~\mathrm{kpc}$, an electron temperature $\rm T_e = 10^{4}~\mathrm{K}$, a uniform electron density $\rm n_e = 500~\mathrm{cm^{-3}}$, 
and a solar oxygen abundance. 
}
\end{table*}

\subsection{Environment} 
\label{subSect:environment}
In the PSF-subtracted cubes, we identify several [O\,\textsc{iii}]-LE, possibly associated with companion galaxies in the process of a merger with the QSO hosts or gas clumps. In this section we present them.

\subsubsection{Line-emitters in the vicinity of J0859} \label{subsubSect:lineemittersj0859}

\begin{figure*}
\centering
\includegraphics[width=0.97\linewidth, trim=0mm 4mm 0mm 0mm,clip]{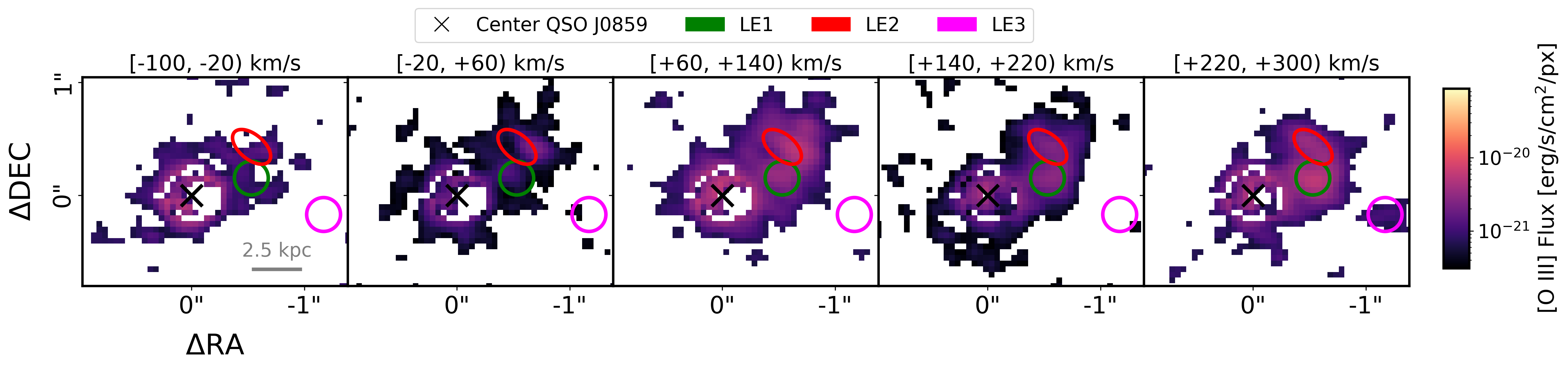}
\caption{J0859 [O\,\textsc{iii}] velocity-channel maps extracted from the PSF subtracted cube. Only spaxels with ${\rm S/N}>2$ are plotted. The three regions in which we found a significant contribution of [O\,\textsc{iii}] are represented with green (LE1), red (LE2) and magenta (LE3) ellipses. The center of the QSO is represented with a black cross.}
\label{fig:fluxmap_clumps_j0859}
\end{figure*}

\begin{figure}
\centering
\includegraphics[width=0.97\linewidth]{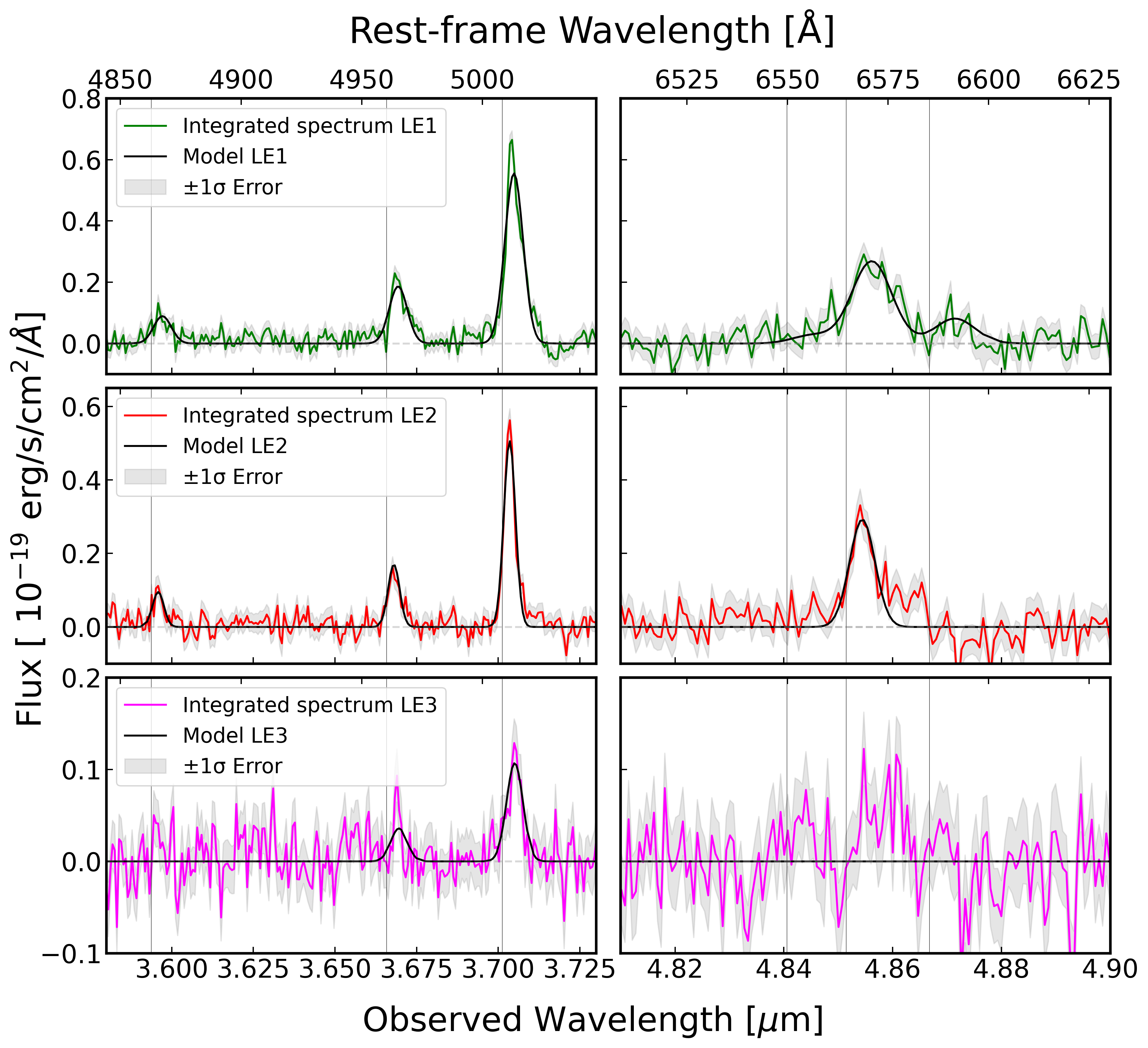}
\caption{Integrated spectra of the three LEs in the vicinity of J0859, shown in Fig.~\ref{fig:fluxmap_clumps_j0859}. The left panel displays the H$\beta$, [O\,\textsc{iii}] doublet spectra, and the right the H$\alpha$ and [N\,\textsc{ii}] doublet, for the three emitting regions, LE1, LE2, LE3 in green, red and magenta, respectively. The best-fit model of each LE is represented with a solid black line. The vertical lines mark the location of the emission lines at the redshift of J0859.}
\label{fig:spectrum_clumps_J0859}
\end{figure}

Our QSO-subtracted cube reveals three extended \oiii-emission regions in the surroundings of J0859, identified as line-emitters LE1-3 in Fig.~\ref{fig:fluxmap_clumps_j0859}. We identified them by inspecting the \oiii\ velocity channels maps. All three are redshifted with respect to the systemic velocity of the QSO. Their integrated spectra, shown in Fig.~\ref{fig:spectrum_clumps_J0859}, were extracted selecting to maximize the S/N ratio of the [O\,\textsc{iii}] emission. We fit the emission lines with a single Gaussian component.

Line-emitter~1 (LE1) is redshifted by $291 \pm6$ km\,s$^{-1}$ relative to the systemic velocity of the QSO. Its emission lines are relatively narrow, 
with a $\mathrm{FWHM}=525\pm 15$ km\,s$^{-1}$. 
The \oiii\ emission 
is accompanied by detections of H$\beta$, H$\alpha$, and [N\,\textsc{ii}], indicating the presence of a chemically enriched emitting gas region. This emitter is located at a projected distance of 0.55\arcsec\ (3.1\,kpc) from the QSO. 

The second source LE2 lies close to LE1 in projection. The projected distance to the QSO is 3.8\,kpc. The emission of this region shows a velocity offset of $184\pm6$ km\,s$^{-1}$ to the QSO, and line width $\mathrm{FWHM}=326\pm 13 $ km\,s$^{-1}$. It is also detected in \Ha. 
This emission may originate from multiple sub-clumps, two or three, partially blended within a single aperture (see Fig.~\ref{fig:fluxmap_clumps_j0859}).

Line-emitter~3 (LE3) lies at a greater projected distance from the QSO, at 6.7\,kpc and shows a larger velocity offset of $310\pm40$ km\,s$^{-1}$ and an intermediate line width, with $\mathrm{FWHM}=470\pm 86$ km\,s$^{-1}$. We detect neither H$\alpha$, nor H$\beta$.

These detections represent the first identification of LEs in the field of view (FoV) of this QSO. Previous observations targeting the \CIIshort\ emission line did not reveal any nearby \CIIshort\ emitters (\citealt{izumi2018}). The properties of all emitters are listed in Table \ref{tab:line_emitters}.

\begin{figure*}
\centering
\includegraphics[width=0.97\linewidth, trim=0mm 4mm 0mm 0mm,clip]{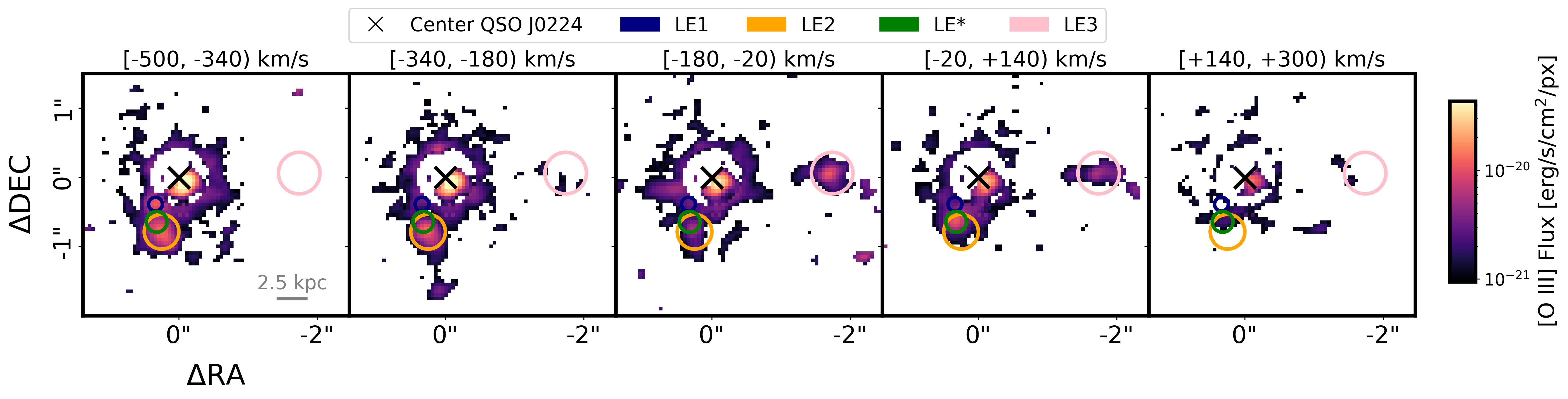}
\caption{J0224 [O\,\textsc{iii}] velocity-channel maps extracted from the PSF subtracted cube. Only spaxels with ${\rm S/N}>2$ are plotted. The four different regions in which we found a significant contribution of [O\,\textsc{iii}] are represented with blue, orange, green and pink ellipses for LE1, LE2, LE* and LE3, respectively. The center of the QSO is represented with a black cross.}
\label{fig:fluxmap_clumps_j0224}
\end{figure*}

\begin{figure}
\centering
\includegraphics[width=0.97\linewidth]{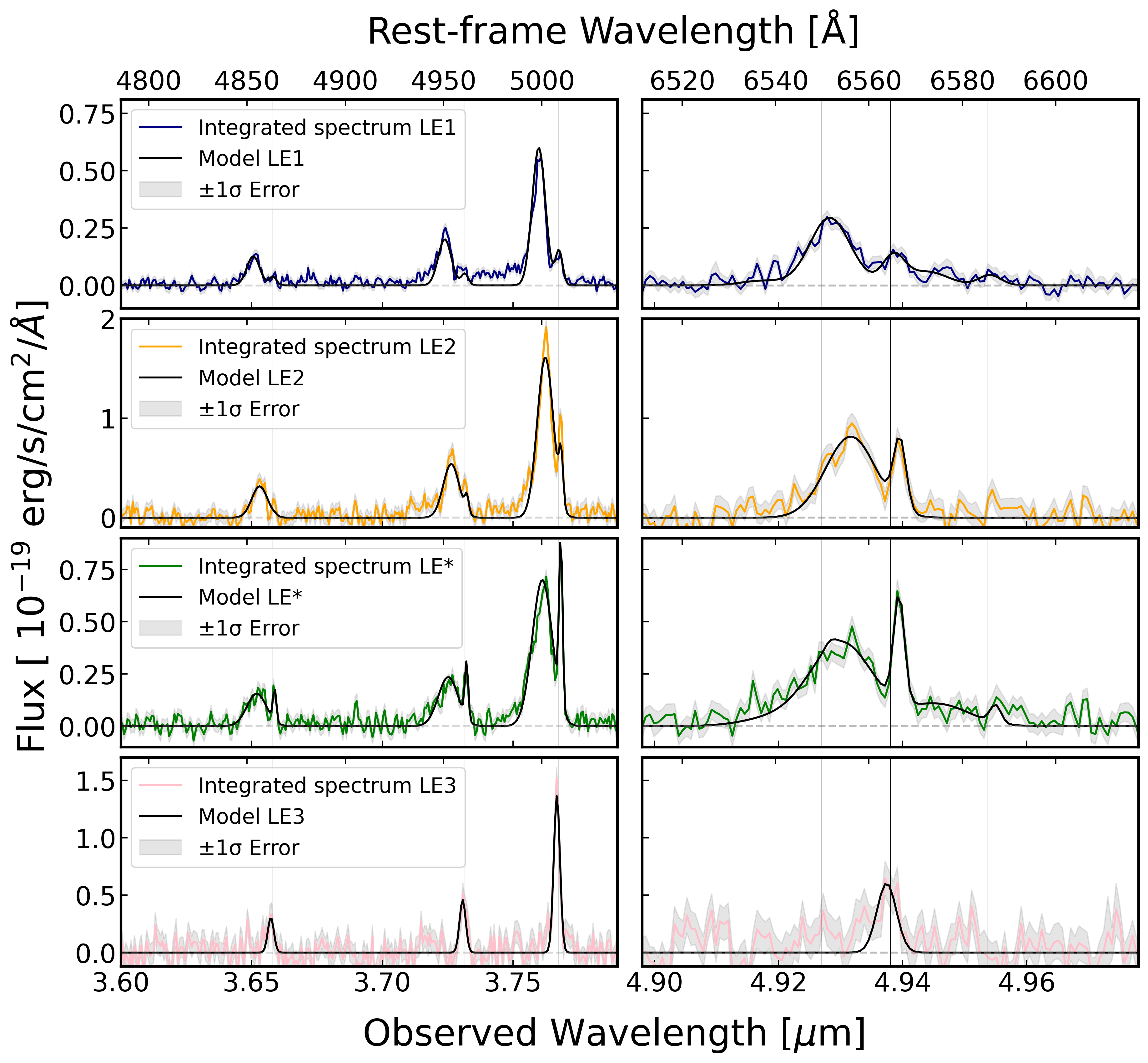}
\caption{Integrated spectra of the four LEs in the vicinity of J0224, shown in Fig.~\ref{fig:fluxmap_clumps_j0224}. The left panel displays the H$\beta$, [O\,\textsc{iii}] doublet spectra, and the right the H$\alpha$ and [N\,\textsc{ii}] doublet, for the four emitting regions, LE1, LE2, LE*, LE3, in blue, orange, green and pink, respectively. The best-fit model of each LE is represented with a solid black line. The vertical lines mark the location of the emission lines at the redshift of J0224.
}
\label{fig:spectrum_clumps_J0224}
\end{figure}

\subsubsection{Line-emitters in the vicinity of J0224} \label{subsubSect:lineemittersj0224}

The QSO subtracted cube reveals three extended narrow-line emission regions as shown in Fig.~\ref{fig:fluxmap_clumps_j0224} and labeled as LE1, LE2, and LE3. We fit the emission lines with either one or two Gaussian components.


To the south-east of the QSO, we identify a region containing three tentative \oiii\ LEs (LE1, LE2, LE* in blue, orange and green circles, respectively, in Fig.~\ref{fig:fluxmap_clumps_j0224}; with the corresponding spectra shown in Fig.~\ref{fig:spectrum_clumps_J0224}). The spectra of both LE1 and LE2 apertures show a secondary peak in both \oiii\ and H$\alpha$ at the same velocity of the primary peak of LE* (green aperture). In the corresponding flux map at velocities [$-20$, $+140$]~\kms\ (Fig.~\ref{fig:fluxmap_clumps_j0224}), there is a faint feature within the orange circle that may be associated with this spectral peak, which falls within the LE* circle. However, this LE* lies along the line of sight of the other two, so it cannot be clearly isolated in the image.
We therefore model LE1 and LE2 using two Gaussian components: one associated with LE*, redshifted with respect to the QSO by $\approx$\,90\,\kms, and another component associated with LE1 or LE2, respectively. LE1 is at a projected distance from the QSO of 2.9\,kpc and is blueshifted with respect to the QSO redshift by $-589\pm5$ \kms. The width of the \oiii\ is $\mathrm{FWHM}=468\pm 10 $ \kms. LE2 is at a projected distance of 4.6\,kpc from the QSO and is blueshifted by $-389 \pm7$ \kms. The \oiii\ has a $\mathrm{FWHM}$ of $572\pm 18 $ \kms. LE* is modeled using two Gaussian components: one associated to LE2 and another one associated to this LE*. LE* is at a projected distance of 4.0\,kpc from the QSO. The \oiii\ has a $\mathrm{FWHM} = 123\pm 6 $ \kms. 

Line-emitter~3 (LE3) is located farther from the QSO, at a projected distance of 9.6\,kpc. It has a smaller velocity offset of $-37\pm6$ km\,s$^{-1}$ and its \oiii\ line has a $\mathrm{FWHM}$ of $200\pm 18$ km\,s$^{-1}$. We do not detect [N\,\textsc{ii}], but we detect \Hb\ and \Ha. There may be another line-emitter to the east of LE3; however, as it lies at the border of the FoV, its identification is uncertain.

We also identify a galaxy at \textit{z}\,=\,2 (\citealt{li_ho26}), located at a projected distance of 2.7\,kpc from the QSO, and detected in rest-frame near-infrared emission lines ([S\,\textsc{iii}], He\,\textsc{i}, Pa $\gamma$, and Pa$\beta$). We present a detailed study of this galaxy in Appendix~\ref{galaxyz2}.

\subsection{Nature of the [O\,\textsc{iii}]-emitters} \label{subSect:nature_emitters}

Both QSOs show several LEs within the NIRSpec FoVs, whose possible nature we discuss in this section. Previous ALMA observations did not reveal the presence of nearby \CIIshort\ emitters (\citealt{wang_26}). Assuming the same [O\textsc{iii}]/[C\textsc{ii}] ratio for the QSOs and their LEs, the [O\textsc{iii}] emission would be a factor of 18 brighter than the [C\textsc{ii}] in both J0859 and J0224 (\citealt{izumi2018} and \citealt{wang_24}, respectively). Given the sensitivity of the ALMA observations, the expected [C\textsc{ii}] from all the J0859 LEs would remain undetected, 
while that from LE1 and LE3 of J0224 would result in very low S/N detection. 

We use the measured flux ratios and the upper limits to place our emitters in the BPT diagram (Fig.~\ref{fig:bpt}) and further constrain their dominant ionization sources, except for LE3 of J0859, in which we detect neither \Ha\ nor \nii. 
LE1 of J0859, as well as LE1 of J0224, lie in the AGN-ionized region of the BPT diagram. In contrast, LE2 of J0859 and LE2 and LE3 of J0224 lie in the star-forming region, toward the upper left corner of the BPT (or in the region with high \oiii/\Hb\ and low \nii/\Ha). However, photoionization models predict that AGN hosted by low-mass ($\rm M_\star$), low-metallicity ($Z$) galaxies are shifted towards the upper-left region of the BPT diagram, overlapping with the star-forming sequence (\citealt{nakajima_maiolino_22, ubler2023, Hirschmann_2023, nikko_2025}). 
Therefore, AGN in the early Universe may also populate the star-forming region, to the left of the AGN branch, so the emitters found cannot be unambiguously attributed to SF.

To further investigate whether these LEs could be associated with star-forming galaxies, we first estimated their SFRs from the extinction-corrected H$\alpha$ luminosities, following the calibration of \citet{Kennicutt-Evans+12} (see also \citealt{murphy_2011, hao_11}). The extinction correction was derived from the observed H$\alpha$/H$\beta$ ratio, assuming case B recombination and an intrinsic Balmer decrement of 2.86 for $\rm T_e=10^4$ K and $\rm n_e=500$ cm$^{-3}$ (\citealt{Osterbrock_Pogge_1985}), and adopting the attenuation curve of \citet{Calzetti+00} (following e.g., \citealt{marshall25}). LE1 and LE2 of J0859 have \Ha\ dust-corrected luminosities of 8.3\,$\times\, 10^{41}\,\mathrm{erg\ s^{-1}}$ and 1.2\,$\times\, 10^{42}\,\mathrm{erg\ s^{-1}}$ and 4.2\,$\times\,10^{42}$\,--\,1.2\,$\times\,10^{43}\,\mathrm{erg\ s^{-1}}$ for the LEs of J0224. This translates into recent SFRs ($<10\,\rm Myr$) below 20\,M$_\odot$ yr$^{-1}$ for the detected regions of J0859, and SFR in the range of 38\,--\,73\,M$_\odot$ yr$^{-1}$ for the LEs of J0224 (see \ref{tab:line_emitters}). 
We then calculate the mass of the ionized gas traced by H$\alpha$ following \cite{Osterbrock+Ferland+06} and assuming $\rm T_e = 10^{4}~\mathrm{K}$ and $\rm n_e = 500~\mathrm{cm^{-3}}$. 
For LE1 and LE2 of J0859 to be main-sequence galaxies, their expected stellar masses should be $\approx 10^{9}$\,M$_\odot$ (\citealt{Popesso+23}), while for the LEs of J0224, their expected stellar masses are $\approx 10^{10}$ M$_\odot$. 
The inferred ionized-gas masses are a factor of $\times\,100$ lower than their stellar masses. 
We compare the LEs with the \Ha\ emission line galaxies at $z>6$ (\citealt{pirie_25}). 
These galaxies have \Ha\ luminosities that span a range 10$^{41.6-42.8}~\mathrm{erg\,s^{-1}}$ and 
stellar masses of the order of $10^{8-9}$~M$_\odot$, so comparable to our results.

The \Ha\ line widths provide an additional diagnostic. The measured velocity offsets and broad line widths, with FWHM values reaching a few hundred km\,s$^{-1}$, are significantly larger, except for LE3 of J0224, than those typically observed in star-forming galaxies at similar redshift ($\lesssim$\,200\,\kms; \citealt{degraaff_24}). These broad profiles and disturbed kinematics suggest that the ionized gas is likely affected by non-gravitational processes, such as interactions between galaxies. In particular, interactions with nearby companions could produce disturbed gas kinematics, consistent with the complex morphologies of the systems showing tidal features. 
This interpretation is also consistent with simulations of $z\approx6$ QSOs, which predict frequent interactions with companion galaxies (\citealt{dimascia_21, zana_22}). 
However, the stellar continuum is not detected in any of the LEs in our NIRSpec data, given their limited sensitivity: assuming a mass-to-light ratio of M$_\star$/L = 3~M$_\odot$/L$_\odot$ (e.g. \citealt{Bell2003}), our data are sensitive only to stellar masses above $\approx 10^{11}$~M$_\odot$.

Other possible scenarios include gas clumps in the vicinity of a QSO or the result of gas ejected in past outflows, as we do not detect stellar continuum emission. 
In the latter case, transporting the measured ionized gas masses to the measured projected distances at the observed velocities would require mass rates of $\approx$ 1.9 and 0.5 $\rm M_\odot$~yr$^{-1}$, respectively for LE1 and LE2 of J0859 (LE3 is not included, as only an upper limit on its gas mass is available). This corresponds to a total mass rate of $\approx$ 2.4 $\rm M_\odot$~yr$^{-1}$. 
In the case of the LE1--3 of J0224 the required mass rates are 16.6, 3.5 and 0.2 $\rm M_\odot$~yr$^{-1}$, respectively, thus in total, the mass rate is $\approx$\,20.3 $\rm M_\odot$~yr$^{-1}$. 
These values are a factor of 10 lower than the measured outflow mass rates computed in Sect.~\ref{subSect:outflow}.
Nevertheless, this interpretation is not straightforward, as all the LEs of J0859 are redshifted with respect to the systemic velocity of their respective QSOs. This is less naturally explained by the outflow scenario.



In summary, the \Ha\ luminosities, SFRs, and ionized-gas masses of the LEs are compatible with the $z\sim6$ \Ha\ emitter population. However, the stellar continuum is not detected in any of the LEs, preventing us from confirming they are star-forming galaxies. Their broad line profiles and disturbed kinematics indicate that the gas is affected by non-gravitational processes. Together with the complex morphologies, the presence of tidal features in J0224, and the fact that all LEs of J0859 are redshifted with respect to the systemic velocity of the QSO, these properties favour an interpretation in which the LEs are associated with close interacting companions. Although gas clumps in the QSO environments or material expelled in past AGN-driven outflows remain possible alternatives, the observed kinematics and morphologies make an interaction scenario more compelling.

\section{Discussion}
\label{discussion}

\subsection{Black hole mass growth} \label{subSect:bh_growth}

From a theoretical perspective, forming billion-solar-mass BHs within the first billion years requires either very massive initial seeds or extremely efficient accretion histories. Different scenarios are commonly invoked. Remnants of Population III stars, formed in metal-free environments, 
provide a natural pathway to "light seeds" of $\approx$\,10\,–\,100\,M$_\odot$ 
(\citealt{madaurees2001, singh23}). Another scenario considers more massive seeds (intermediate-mass seeds, $\approx$\,10$^3$\,--\,10$^4$ M$_\odot$) that can arise from dynamical processes in dense stellar clusters, including runaway stellar mergers or hierarchical BH mergers (\citealt{reinoso_2018, antonini_2018}). In addition, "heavy seeds" ($\approx$\,10$^5$\,--\,10$^6$ M$_\odot$) may form through the collapse of supermassive stars in atomic-cooling halos 
(\citealt{lodato2006, latif2013}). However, the latter conditions are expected to be rare and they are typically expected by \textit{z}\,$\approx$\,15\,--\,20 (e.g., \citealt{valiante_16}), below the commonly adopted Pop III seed formation at redshift of 20\,--\,30. Alternative scenarios include primordial BHs and the collapse of cosmic string loops, which could produce seeds before galaxy assembly, although these models remain highly unconstrained (see the reviews \citealt{carr} and \citealt{volonteri_review}). 

In this context, the BH masses and accretion rates of J0859 and J0224 provide an opportunity to investigate the growth requirements of QSOs within the EoR. The two objects occupy different regions of the BH mass-bolometric luminosity plane (see Fig.~\ref{fig:mbh_LBOL}). J0224 hosts a BH of mass $\rm M_{\rm BH}=(3.4^{+9.1}_{-2.5}) \times 10^{9}\,M_\odot$ accreting at $\lambda_{\mathrm{Edd}} = 0.4^{+0.7}_{-0.3} $. It lies among the $z>$6 QSOs in the HYPERION and XQR-30 samples, as well as in previous GA-NIFS studies. 
The existence of this population 
less than 1 Gyr after the Big Bang motivates the debate on BH seeding (\citealt{fan_2023}). J0859, in contrast, hosts a BH of mass  $\rm M_{\rm BH}=(4^{+9}_{-3}) \times 10^{8}\,M_\odot$ with $\lambda_{\mathrm{Edd}} = 0.3^{+0.5}_{-0.2} $, which places it closer to the bulk of the lower-$z$ SDSS QSOs than to other $z>$\,6 QSOs. 

A test of whether the observed BH masses can be reached within the available cosmic time is to estimate the initial seed masses required under different accretion histories. Using Eq.~(3) and Eq.~(4) from \cite{Belladitta_2022}, and assuming a radiative efficiency $\eta$\,=\,0.1 (\citealt{Trakhtenbrot_2017}), we calculate the seed masses required to reproduce the observed BH masses of J0859 and J0224. 
If the seeds formed at $z\sim30$, when the first stars and galaxies are thought to have formed (\citealt{BROMM_yoshida}), about 760 and 735 Myr elapsed before the epochs at which we observe the two QSOs, respectively, and the currently observed accretion rates would then require seed masses of $\gtrsim10^{7}\,\rm M_\odot$. Both values lie well above the three previously mentioned BH seeds scenarios.

\begin{figure}
\centering
\includegraphics[width=0.97\linewidth]{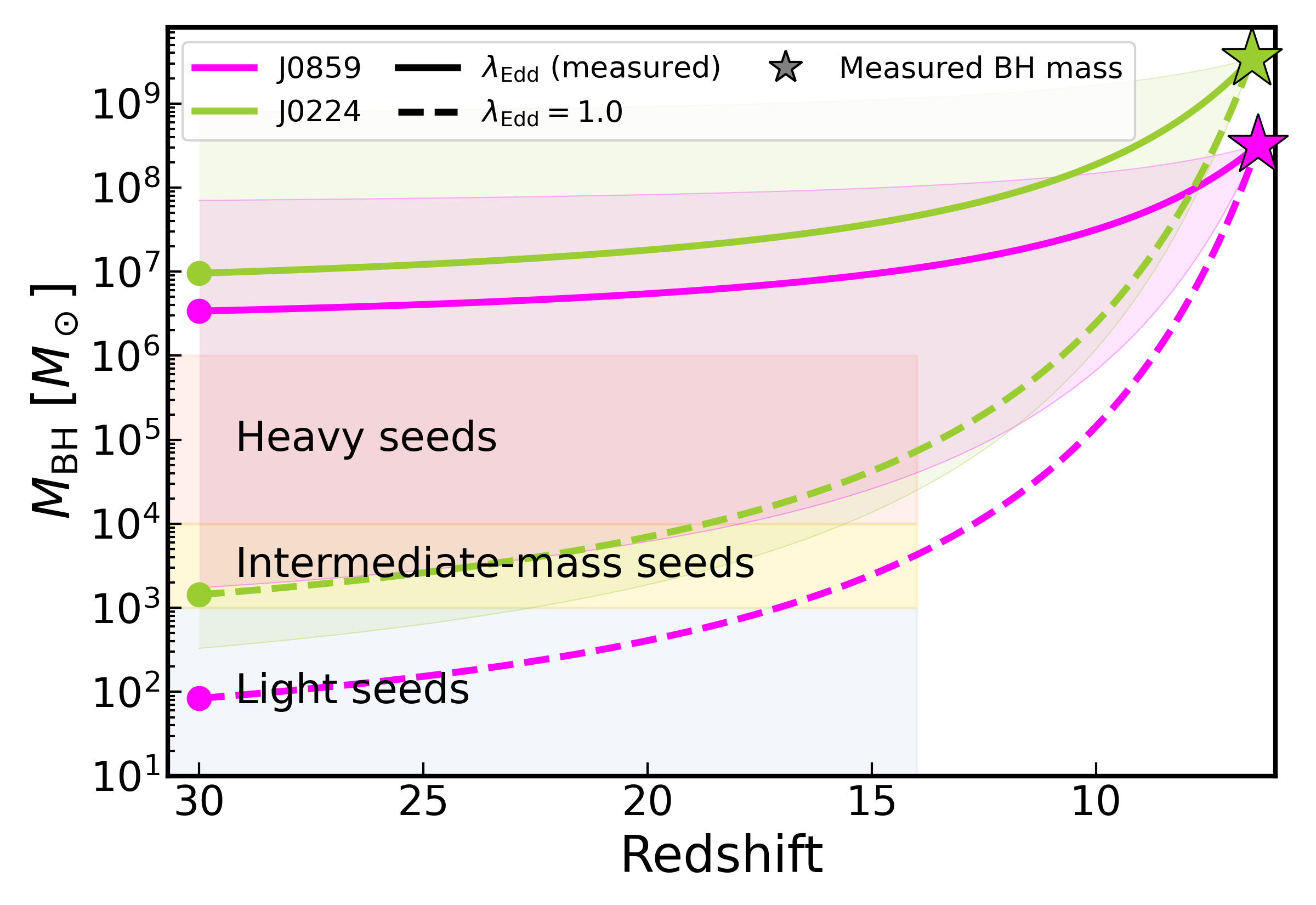}
\caption{BH growth tracks for J0859 and J0224. Starting from the measured BH masses (purple and green star symbols for J0859 and J0224, respectively), the curves show the mass at earlier times assuming continuous growth from $z = 30$. Solid lines assume the $\lambda_{\mathrm{Edd}}$ measured for each QSO, purple for J0859 and green for J0224. Dashed lines assume growth at the Eddington limit ($\lambda_{\mathrm{Edd}} =1$). The shaded purple and green bands show the effect of the uncertainty on the Eddington ratio of both QSOs. The circles at $z =30$ mark the seed masses required in each case. The colored background boxes indicate the approximate mass ranges of light, intermediate-mass and heavy seeds required to grow to the BH. }
\label{fig:bh_growth}
\end{figure}

However, these estimates should be interpreted as conditional. 
In particular, the Eddington ratios derived from SE measurements represent instantaneous estimates and do not reflect the long-term average accretion rates. The inferred seed masses are also affected by the $\sim0.4$~dex systematic uncertainty associated with SE BH mass estimators (see Sect.~\ref{subSect:bhm}). 
Less massive seeds can be inferred provided that the BHs experienced more efficient accretion phases in the past. For instance, in the case of J0224, the Eddington ratio uncertainty is compatible with accretion at the Eddington limit. In this case, if the BH had accreted at $\lambda_{\rm Edd}\simeq1$ since its formation, the required seed mass would be only $\sim10^{3}\,\rm M_\odot$. Although this would alleviate the tension with early BH growth, such a seed would still be more massive than the typical Population III stellar remnants and would instead be consistent with an intermediate-mass seed or a scenario involving subsequent rapid growth. If we consider the uncertainties measured in the $\lambda_{\rm Edd}$, we get $\lambda_{\rm Edd}$\,=\,1.1, and thus compatible with the light-seeds scenario. In contrast, for J0859 the Eddington ratio is not compatible with $\lambda_{\rm Edd}\simeq1$ within 1$\sigma$ uncertainties. Had the BH accreted at the Eddington limit since its formation, the required seed mass would be only $\sim10^{2}\,\rm M_\odot$. However, given the measured $\lambda_{\rm Edd}$ ($\lambda_{\mathrm{Edd}} = 0.3^{+0.5}_{-0.2} $), the upper bound implies a seed of mass $\sim10^{3}\,\rm M_\odot$. 
In summary, J0224 poses a more stringent challenge to models of early BH growth than J0859, owing to its substantially higher BH mass and earlier redshift (see Fig.~\ref{fig:bh_growth}).

\subsection{Black hole -- Host co-evolution} 

To further investigate the relation between BH growth and host-galaxy assembly, we estimate the BH-to-stellar mass ratio (M$_{\rm BH}/\rm M_\star$). Using the BH masses derived in this work (see Sect.~\ref{subSect:bhm}) and the dynamical mass, $\rm M_{dyn}=6 \times 10^{10}\,M_\odot$ for J0859 (from \CIIshort, \citealt{izumi2018}, no stellar mass estimate is available so we adopt the dynamical mass as a proxy of the $\rm M_\star$), and $\rm M_\star=4.4 \times 10^{11}\,M_\odot$ for J0224 (based on SED fitting; \citealt{li_ho26}), the BH-to-stellar mass ratios in both cases are $\approx$\,1\%. This value is an order of magnitude higher than the local \cite{reines_volonteri_2015} and \cite{greene_strader_2020} relations. Such SMBHs relative to their host galaxies are consistent with recent JWST findings for broad-line AGN at $z>4$ (e.g., \citealt{ Harikane+23b, maiolino_24_agn, ubler_26_review}) and with previous studies of luminous QSOs the EoR (e.g., \citealt{stone24, Marshall_2024}). This suggests that BH growth may have occurred before the stellar component was fully assembled, possibly as a result of massive seeds or phases of rapid accretion during the early evolution of these systems. However, several caveats should be considered. First, the selection criteria for QSOs may bias the sample towards the most massive objects. Second, as already mentioned the uncertainties associated to the SE BH mass estimators (\citealt{netzer_26}) and the adopted $\rm M_\star$ values arise from different estimation methods.

The environments of the QSOs may play a role in sustaining their accretion. Previous works have probed the surroundings of our targets. \cite{wang_26} studied the environment of J0224, finding two \oiii-emitters within $|\Delta \rm v|<1000$~\kms. Across their sample of 25 QSOs at $z>6.5$, the number of companions ranges from zero to twenty, suggesting that QSO environments are intrinsically diverse and that a significant overdensity is not required to grow a billion-solar-mass BH. 
This is in line with the LEs at 3\,--\,10~kpc found here. Both QSOs are accompanied by \oiii-emitters at projected distances of 3\,--\,10~kpc, which show disturbed kinematics, and no detected stellar continuum (see Sect.~\ref{subSect:nature_emitters}). We interpret them as merging companions or gas clumps. Interactions of this type can remove angular momentum from the gas and drive it towards the nucleus. Simulations indicate that mergers and cold inflows are important for the rapid growth of the first QSOs (e.g., \citealt{dimatteo_05}). Companions and interacting systems have been reported around other high-$z$ QSOs (e.g., \citealt{Marshall_2024}) and AGNs (\citealt{Perna+23, perna_2025_duals, bertola_2025}), supporting a connection between mergers and rapid early BH growth. However, the LEs in our fields are not detected in \CIIshort, and our data cannot establish whether they supply gas to the nucleus. The connection between the environment and the accretion state remains plausible, but we cannot test it.


Differences in the ionized outflow properties may also reflect different stages of BH growth and feedback. Previous studies have reported a tendency for more luminous AGNs and those hosting more massive or rapidly accreting BHs to show faster outflows (e.g., \citealt{Perna2017a, Rojas2020}). Consistently, J0224 exhibits a faster and more powerful ionized outflow than J0859, with kinetic powers of $\approx 0.1\, \rm L_{ bol}$ and $\approx 0.002\,\rm L_{ bol}$, respectively, although these values remain subject to significant uncertainties in the gas density and geometry of the outflows. The mass outflow rates and kinetic powers of both QSO are consistent with the scatter of previous studies at similar redshift (e.g., \citealt{bertola_2025, venturi_2025} and literature compilations therein). 



The distinct accretion and outflow properties of the two QSOs further illustrate the diversity of nuclear activity. Together, these results emphasize that understanding the assembly of the first massive BHs requires considering their time-dependent accretion histories, feedback, and galactic environments.



\section{Conclusions and summary} \label{conclusions}

We present near-infrared IFS observations of the \textit{z}\,=\,6.39 quasar J0859 and the \textit{z}\,=\,6.52 quasar J0224, obtained as part of the GA-NIFS GTO program, to probe different regimes of BH growth and feedback during the EoR. The main results are summarized below:

   \begin{itemize}
      \item We analyzed the integrated spectra of both QSOs using the sRMS technique. 
      By suppressing emission that is effectively unresolved within the PSF, the sRMS highlights spatial variations in the emission, including those occurring on scales smaller than the PSF, allowing us to constrain the kinematics of narrow-line components without relying solely on line-decomposition assumptions in the integrated spectrum. Our results demonstrate its potential as a tool for investigating the complex emission-line properties of high-redshift QSOs, particularly when spatially distinct components are difficult to separate directly in the data cubes.
      
      \item We measured BH masses from the broad H$\alpha$ and H$\beta$ lines, the best-calibrated single-epoch virial estimators. We derived a best estimate for the BH mass in J0859 of $\rm M_{ BH}=(4.2^{+9.0}_{-3.1}) \times 10^{8}\,\rm M_\odot$. Our values imply an Eddington ratio of $\lambda_{\mathrm{Edd}} = 0.3^{+0.5}_{-0.2}$. Previous estimates of the BH mass based on C\,\textsc{iv} and Mg\,\textsc{ii} were $\times\,10$ lower. This discrepancy may be due to the emission of NLR. 
In the case of J0224, we derived a BH mass of $\rm M_{\rm BH}=(3.4^{+9.1}_{-2.5}) \times 10^{9}\,M_\odot$, consistent with previous estimates based on Mg\,\textsc{ii}, and an Eddington ratio of $\lambda_{\mathrm{Edd}} = 0.4^{+0.7}_{-0.3} $. The inferred masses and accretion rates place the two QSOs in different regions of the BH mass–luminosity plane.
      
      \item We detected broad kinematic components in the integrated spectra of both QSOs, providing evidence for warm ionized outflows traced by \oiii\ and \Hb. The sRMS technique, together with PSF subtraction, allows us to identify off-nuclear components: the sRMS spectrum reveals faint, spatially varying \oiii\ emission that is consistent with the outflow components detected in the PSF-subtracted cubes, hinting at outflows extended up to $\sim1$~kpc, although their detailed morphology cannot be robustly established. We measured \Hb\ mass outflow rates and kinetic powers of $150\pm40$ $\rm M_\odot$~yr$^{-1}$ and 0.002\,$\rm L_{bol}$, respectively, for J0859, and $2550^{+750}_{-1520}$  $\rm M_\odot$~yr$^{-1}$ and 0.1\,$\rm L_{bol}$ for J0224.
          
      
      \item We identified three extended narrow-line \oiii-emitters around J0859 at projected distances of approximately 3\,--\,7~kpc from the QSO. They exhibit velocity offsets ranging from 180 to 310\,km\,s$^{-1}$ and line widths of FWHM\,$\approx$\,300\,--\,530\,km\,s$^{-1}$. We identify four extended narrow-line [O\,\textsc{iii}]-emitters around J0224 at projected distances of approximately 2.9\,--\,9.6\,kpc from the QSO. They exhibit a broad range of velocity offsets ($\approx$\,-589 to -37\,km\,s$^{-1}$) and line widths (FWHM\,$\approx$\,120\,--\,570\,km\,s$^{-1}$). The disturbed kinematics of all the emitters and their morphologies suggest that they may trace companion galaxies or gas clumps in the vicinity of both QSOs,  further highlighting the complexity of their surrounding  environments. 

      \item We tested different BH growth scenarios for both QSOs. At the measured Eddington ratios, continuous accretion since $z\sim30$ requires seeds of $\gtrsim10^{7}\,\rm M_\odot$ for both, while seeds of $\sim10^{2}$\,--\,$10^{3}\,\rm M_\odot$ are only viable if the BHs accreted at $\lambda_{\rm Edd}\simeq1$ (or above) for most of their history. Both QSOs illustrate the challenge of assembling massive BHs within the available cosmic time and provide complementary examples of BH growth within a few hundred Myr after the Big Bang.

   \end{itemize}

Overall, this study illustrates the potential of JWST/NIRSpec IFS for investigating the central BH, the ionized gas, and the immediate environments of QSOs during the EoR. 
The spatial information provided by IFS, combined with the sRMS technique, allows us to mitigate degeneracies between BLR and NLR emission, identify spatially varying outflow components, and investigate the surrounding gas-rich environments, despite the high redshifts and compactness of the host galaxies.
The two systems studied here show different BH masses, and ionized-gas kinematics. At the same time, the detection of nearby \oiii\ emitters points to complex environments on scales of a few kiloparsecs. Extending this analysis to larger samples, together with observations of additional gas phases, will be essential to determine how BH activity, gas dynamics, and host-galaxy assembly are connected in the early Universe.

\begin{acknowledgements}


We thank Luis Colina for insightful comments and suggestions. 

CPJ, MP, SA and BRP acknowledge support from grant PIB2021-127718NB-100 from the Spanish Ministry of Science and Innovation/State Agency of Research MCIN/AEI/10.13039/501100011033 and by “ERDF A way of making Europe”.

CPJ, BRP, J\'AM acknowledge support from grant PID2024-158856NA-I00 funded by Spanish Ministerio de Ciencia e Innovaci\'on MCIN/AEI/10.13039/501100011033 and by “ERDF A way of making Europe”.

CPJ and MP acknowledge support from grant PID2024-159902NA-I00 from the Spanish Ministry of Science and Innovation/State Agency of Research MCIN/AEI/10.13039/501100011033 and by “ERDF A way of making Europe”. 

MP acknowledges support through the grants RYC2023-044853-I, funded by the Spanish Ministry of Science and Innovation/State Agency of Research MCIN/AEI/10.13039/501100011033, FEDER, and by EFS+.

IL is supported by the European Research Council (ERC) under the European Union’s Horizon 2020 research and innovation programme (DistantDust, Grant agreement No. 101117541).

AJB acknowledges funding from the “FirstGalaxies” Advanced Grant from the European Research Council (ERC) under the European Union’s Horizon 2020 research and innovation program (Grant agreement No. 789056).

EB acknowledges funding through the INAF Ricerca Fondamentale 2024 program (GO grant ``A JWST/MIRI MIRACLE: Mid-IR Activity of Circumnuclear Line Emission'' and RSN1 mini-grant 1.05.24.07.01).

H\"U acknowledges support by the Max Planck Society through the Lise Meitner Excellence Program. H\"U and EP acknowledge funding by the European Union (ERC APEX, 101164796). Views and opinions expressed are however those of the authors only and do not necessarily reflect those of the European Union or the European Research Council Executive Agency. Neither the European Union nor the granting authority can be held responsible for them.

GV acknowledges financial support from the Italian National Institute for Astrophysics (INAF) under the IAF - Astrophysics Fellowships in Italy grant CUP C59J21034720001 - ``AD MAJORA''. 

BT and SZ acknowledge support by European Union’s HE ERC Starting Grant No. 101040227 - WINGS.

RM acknowledges support by the Science and Technology Facilities Council (STFC), by the ERC through Advanced Grant 695671 ``QUENCH'', and by the UKRI Frontier Research grant RISEandFALL. RM also acknowledges funding from a research professorship from the Royal Society.

For the purpose of open access, the authors have applied a Creative Commons Attribution (CC BY) license to the Author Accepted Manuscript version arising from this submission.

This work is based on observations made with the NASA/ESA/CSA James Webb Space Telescope. The data were obtained from the Mikulski Archive for Space Telescopes at the Space Telescope Science Institute, which is operated by the Association of Universities for Research in Astronomy (AURA), Inc., under NASA contract NAS 5-03127 for \textit{JWST}; and from the \href{https://jwst.esac.esa.int/archive/}{European \textit{JWST} archive (e\textit{JWST})} operated by the ESDC. 

Some of the data presented in this paper were obtained from the Mikulski Archive for Space Telescopes (MAST) at the Space Telescope Science Institute. The specific observations analyzed can be accessed via \url{https://doi.org/10.17909/9z3n-8k88}. STScI is operated by the Association of Universities for Research in Astronomy, Inc., under NASA contract NAS5–26555. Support to MAST for these data is provided by the NASA Office of Space Science via grant NAG5–7584 and by other grants and contracts.


\end{acknowledgements}

\bibliographystyle{aa} 
\bibliography{bibliography.bib} 
\onecolumn
\begin{appendix} 



\section{Analysis of J0859}
\begin{figure*} [hbt!]
\centering
\includegraphics[width=0.97\textwidth]{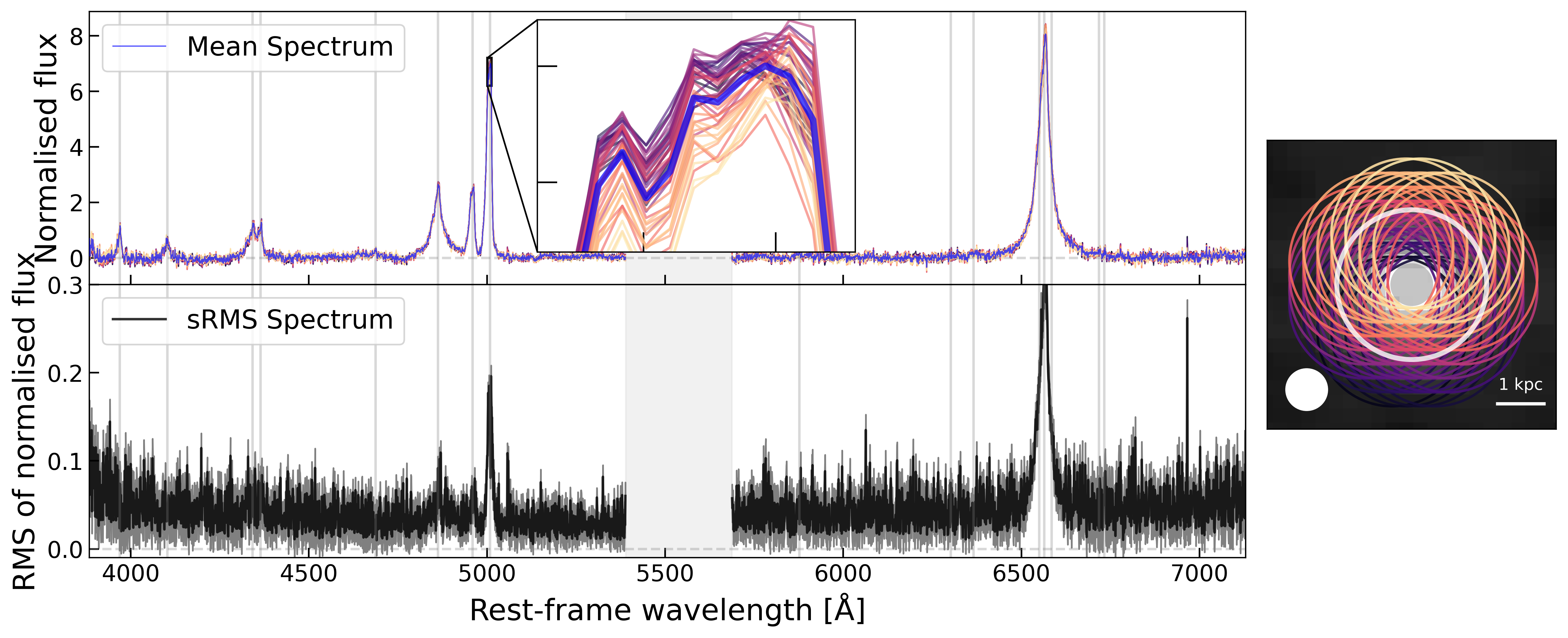}
\caption{Mean and sRMS spectra of J0859. Top left panel: normalised and continuum-subtracted spectra extracted from the different apertures shown in the right panel, each represented by a different color.
The blue line represents the mean of all the integrated spectra. Bottom left panel: sRMS spectrum obtained as explained in Sect.~\ref{subSect:srms}. Vertical lines show the main emission lines, while the gray band shows the detector gap. Right panel: J0859 white light image. The solid white line indicates the reference aperture centered on the QSO, with a radius of r$_{ap}$=3.5$\sigma$$_{\rm PSF}$=0.27\arcsec (as in Fig~\ref{fig:fig1}); the colored circles represent the individual regions used to construct the sRMS spectrum. The filled white circle represents the PSF. }
\label{fig:fig2_j0859}
\end{figure*}

In this section, we show the sRMS spectrum obtained for J0859 (Fig. \ref{fig:fig2_j0859}) and the fitting of the integrated spectrum (Fig. \ref{fig:fig4_j0859}).

\begin{figure*}[hbt!]
\centering
\includegraphics[width=0.97\textwidth]{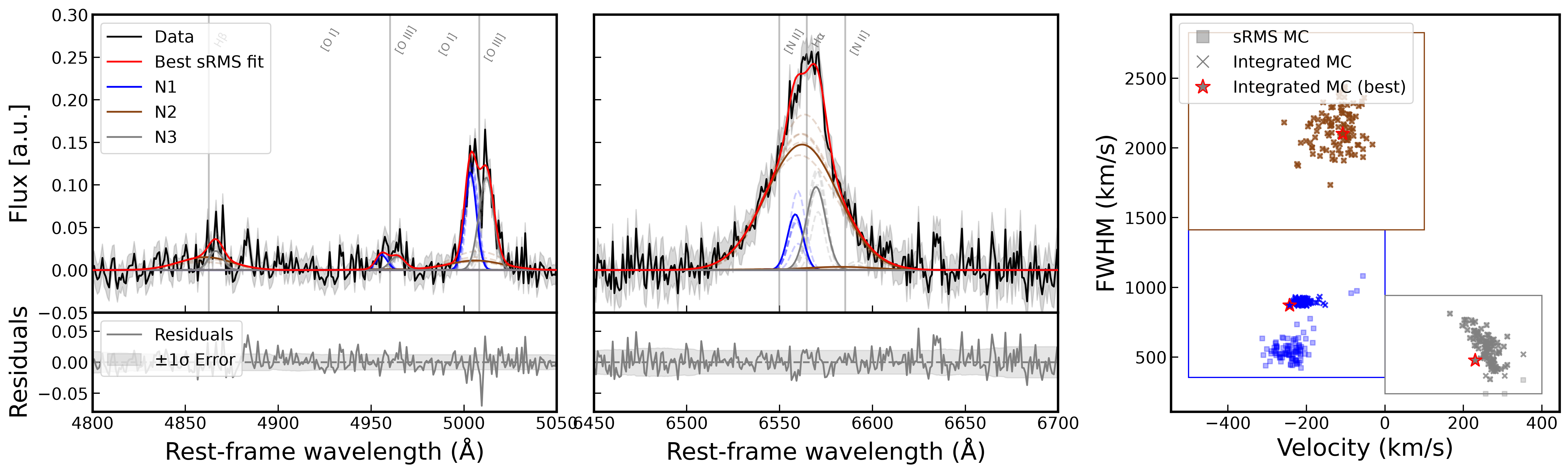} 
\caption{Fitting results of the sRMS spectrum for J0859. The left panel shows the H$\beta$-[O\,\textsc{iii}] region, while the middle panel shows the H$\alpha$-[N\,\textsc{ii}] region. The sRMS spectrum is represented in black. The best-fit is shown in red. The three different line components are color coded according to the legend. The best fit is represented by a solid line, while, for clarity, only five randomly selected MC trials (out of the total of 100) are shown as dashed lines. The lower panels show the corresponding residuals and the 1$\sigma$ error. Right panel: velocity offset, versus FWHM for the three Gaussian kinematic components. Squares and crosses represent the results from the sRMS and integrated-spectrum MC trials, respectively. The red open stars indicate the optimal best-fit parameters (i.e. lowest $\chi^2$) for each narrow component of the integrated spectrum. Component N1, represented in blue is poorly constrained and does not converge to a well-defined region of the plane. Therefore an alternative N1 component is introduced with both velocity and FWHM free for the integrated spectrum (see Fig.~\ref{fig:fig4_j0859}). For the two well-constrained sRMS components, the velocity and FWHM are fixed in the integrated-spectrum modeling; thus, the corresponding squares and crosses overlap. }
\label{fig:RMS_j0859}
\end{figure*}

\begin{figure*}[hbt!]
\centering
\includegraphics[width=0.97\textwidth]{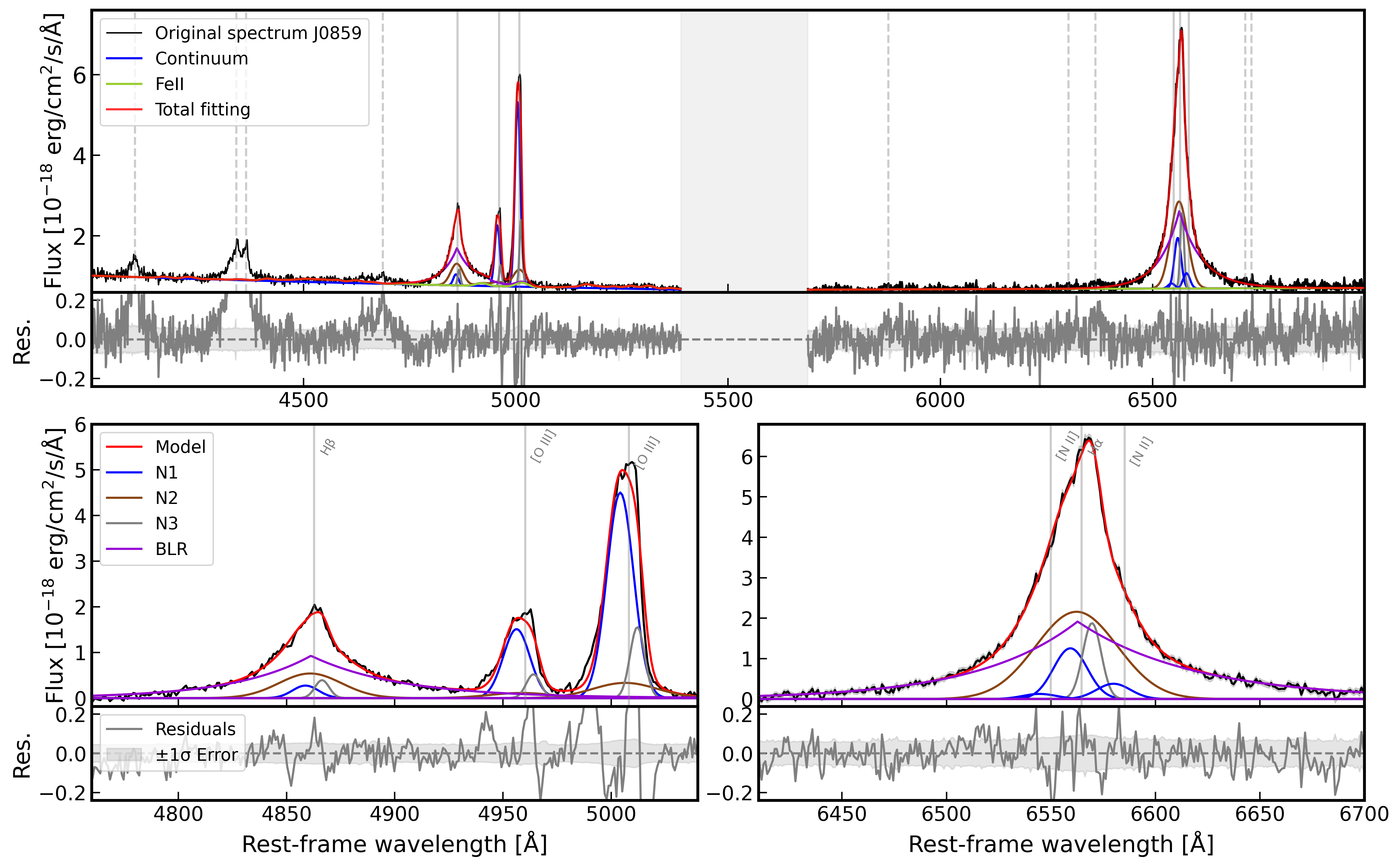}
\caption{Fitting of the continuum, \feii\ and main emission lines for the integrated spectrum of J0859. Top panel: fitting results of the continuum (blue line) and iron (green curve) together with the emission lines in the integrated spectrum from J0859, showing the narrow and broad line components. The observed spectrum extracted from an aperture of radius 0.27\arcsec\ centered on the QSO is shown in black (same as in Fig.~\ref{fig:fig1}). The solid red line represents the total fitting. The residuals of the fitting are shown in the bottom plot. Bottom panel: the continuum- and \feii- subtracted spectrum is shown in black. The left panels show the H$\beta$–[O\,\textsc{iii}] region, while the right panels show the H$\alpha$–[N\,\textsc{ii}] region. The red line represents the total model. The individual component models are color coded according to the legend, following Fig.~\ref{fig:RMS_j0859}. The BLR is shown in violet. Solid (dashed) vertical lines mark the positions, at the systemic redshift, of the emission lines that are (are not) included in the fit. The residuals of the fitting are shown in the lower panels. }
\label{fig:fig4_j0859}
\end{figure*}

\clearpage





\clearpage
\section{Quasar subtraction}\label{appendix_qso}
\begin{figure*} [hbt!]
\centering
\includegraphics[width=0.97\textwidth]{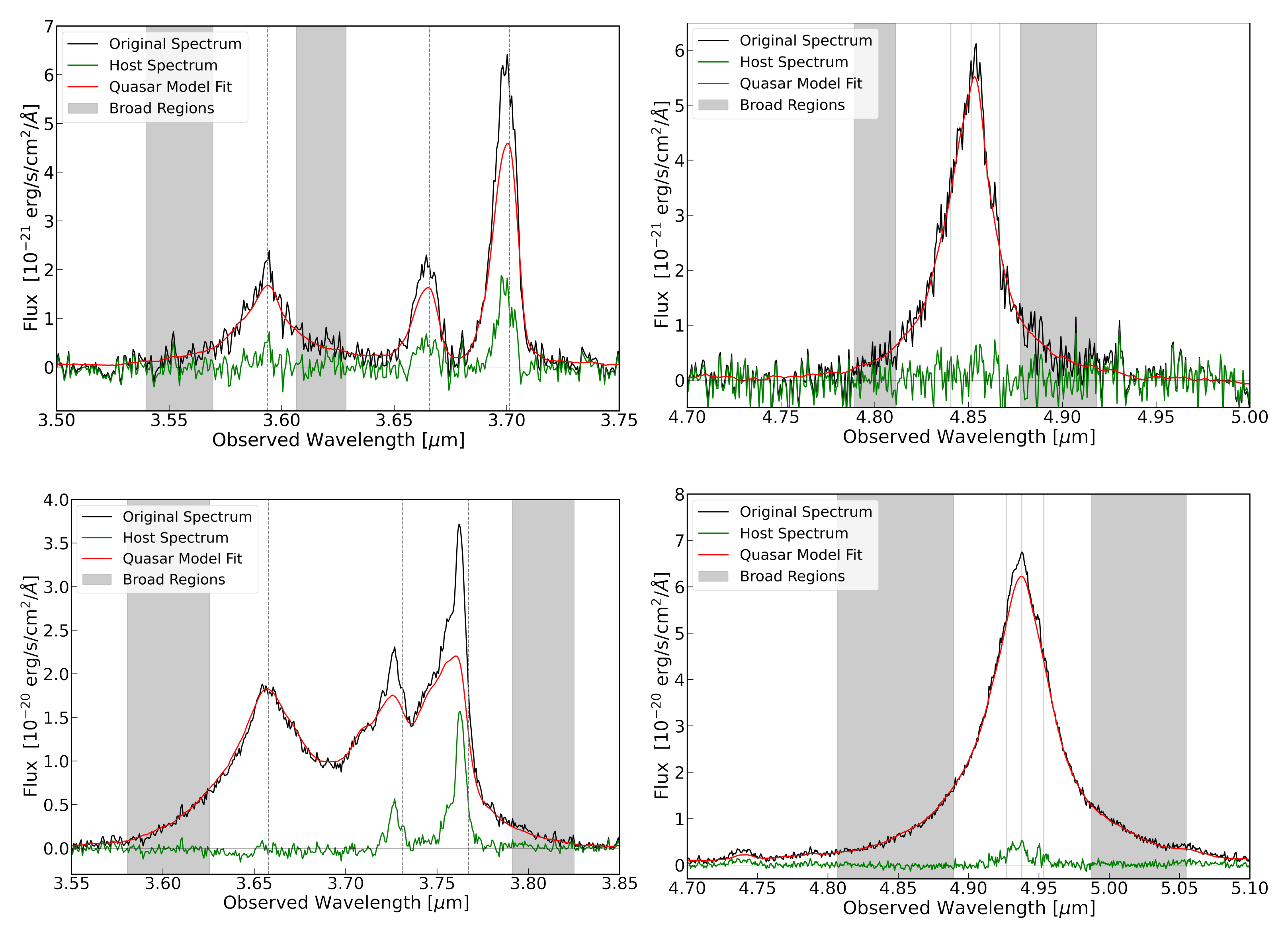}
\caption{
PSF subtraction for J0859 (top panels) and J0224 (bottom panels). Quasar subtraction using the broad H$\beta$ (left) and  H$\alpha$ (right) lines. For J0859, the spectrum in spaxel (42,48) is shown, with the QSO peak located at spaxel (45,48), in image coordinates. For J0224, It is shown the spectrum in spaxel (46,48), with the QSO peak located at spaxel (49,48). The black line corresponds to the continuum-subtracted original spectrum, which contains the QSO and the host galaxy. The red line is the QSO model fit obtained from the integrated spectrum of the QSO (see Sect.~\ref{subSect:qso_subtraction}). The QSO model has been rescaled to match the flux of the spectrum in this spaxel within the wavelengths windows shown by the gray shaded regions, which are dominated by the BLR emission. The green line is the host spectrum, which is the residual of the fit.}
\label{fig:blr_subraction}
\end{figure*}

In Fig.~\ref{fig:blr_subraction} we present the spectra of a spaxel for the results of the PSF subtraction as explained in Sect.~\ref{subSect:qso_subtraction}.

\section{Photoionization} \label{subSect:photoionization}

\begin{figure}
\centering
\includegraphics[width=0.47\linewidth]{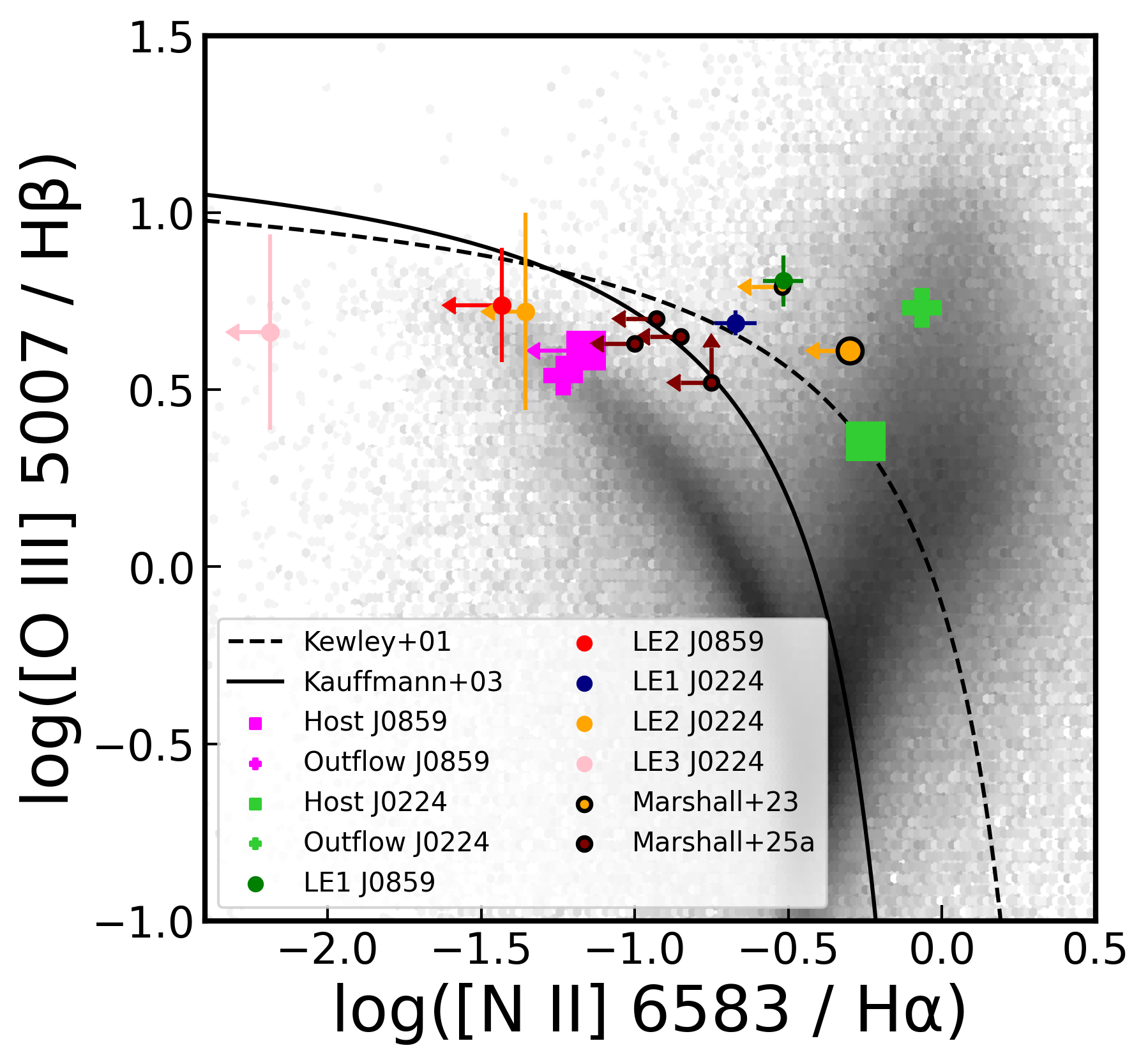}
\caption{BPT diagram. The solid black line shows the theoretical relation of \cite{Kewley_2001}, and the dashed black line shows the empirical relation of \cite{Kauffmann_2003}; both separate galaxies ionized by SF (lower left) from those ionized by AGN (upper right). Pink and green squares represent the host galaxies of J0859 and J0224, respectively, and pink and green crosses represent their outflows. Green and red circles show the LE of J0859, labeled as LE1 and LE2, while blue, orange and light pink circles show LE1--3 of J0224. Gray points show SDSS sources (\citealt{sdss19}). We also include the high redshift QSOs presented in \cite{Marshall_2023,marshall25}.}
\label{fig:bpt}
\end{figure}

The available emission line ratios allow us to investigate the dominant ionization mechanism in the different kinematic components of our sources. We use the classical BPT diagram (\citealt{bpt_1981}) to distinguish between gas photoionized by SF and by AGN. We plot the BPT diagram for the host and the outflow components (defined in Sect.~\ref{subSect:outflow}) in Fig.~\ref{fig:bpt}. The BPT diagrams of the LEs are discussed in Sect.~\ref{subSect:nature_emitters}. In Fig.~\ref{fig:bpt} we also compare with the $z$>6 QSOs presented in \cite{Marshall_2023, marshall25}.

The unperturbed component of J0859 (N3) lies in the SF region of the BPT diagram, suggesting that its narrow-line emission is predominantly powered by stellar photoionization. In contrast, the unperturbed component of J0224 (N4 and N5) falls between the AGN and the SF regions. 
The outflow component of J0224 is located in the AGN-photoionized region, consistent with the expectation that the outflowing gas is primarily ionized by the AGN radiation field. However, the outflow component of J0859 is located in the SF region, which we attribute to degeneracies in the fit of the broad \Ha\ and \nii\ components, rather than a change of ionization source.


The interpretation of BPT diagnostics at high redshift requires caution, as the location of AGN differs from that of local galaxies at low metallicities (\citealt{ubler2023, maiolino_24_agn, juodzbalis_jades_2026}). The BPT diagram can nevertheless be used for both J0859 and J0224, because they are associated with QSOs residing in massive galaxies (see also e.g., \citealt{Marshall_2023, decarli_2024}).

\section{Properties of the line-emitters} \label{le_appendix}

\begin{table*}[h!]
\centering
\caption{Properties of LEs in the vicinity of J0859 and J0224. }
\begin{tabular}{lcccccc}
\toprule
\midrule
& $\rm v$ 
& FWHM 
& Flux [O\,\textsc{iii}]~$\lambda5007$ 
& $\rm E(B-V)$ 
&M$_{\rm gas, H\alpha}$
&SFR(H$\alpha$)$\rm _{dust, corr}$
\\
&[km\,s$^{-1}$] 
&[km\,s$^{-1}$] 
&[$\times10^{-18}$ erg~s$^{-1}$~cm$^{-2}$]
& 
& [$10^{7}\,\rm M_\odot$]
& [$\rm M_\odot$~yr$^{-1}$]
\\
\midrule
\multicolumn{5}{c}{J0859} \\
\midrule
LE1 & $ 291\pm 6$ & $ 525\pm 15 $ & $ 3.9\pm 0.2$  & $ 0.3\pm 0.1$ & $ 2\pm1 $ & $ 16\pm 7$  \\
LE2 & $184 \pm 6$ & $ 326\pm 13$ & $ 2.3\pm 0.1$ & $ 0.3\pm0.1 $& $ 1\pm 1$ & $ 12\pm 5$ \\
LE3 & $ 310\pm 40$ & $469\pm 86 $& $ 0.7\pm 0.2$ & $-$ & $ <0.07 $ & $ <0.3 $ \\
\midrule
\multicolumn{5}{c}{J0224} \\
\midrule
LE1 & $-589 \pm 5$ & $468 \pm 10$ & $ 38\pm 1$  & $ 0.04\pm0.01 $ & $ 8\pm 2$ & $ 73\pm17 $ \\
LE2 & $-389 \pm 7$ & $572 \pm 18$ & $ 12.5\pm $0.5  & $ 0.2\pm 0.1$ & $ 4\pm1 $ & $ 38\pm13 $ \\
LE3 & $-37 \pm 6$ & $200 \pm 18$ & $ 40.9\pm3.3 $  & $ 0 $ & $ 6\pm4 $ & $54\pm 39$ \\
\bottomrule
\end{tabular}
\tablefoot{Velocities are given relative to the systemic redshift of the QSO. The SFR is corrected for dust attenuation.}
\label{tab:line_emitters}
\end{table*}


\section{J0859: Are we observing a high-\textit{z} analogue of a Narrow-Line Seyfert~1?} \label{subSect:seyfert}

NLSy1s are a subclass of type-1 AGN, empirically defined by narrow permitted Balmer emission lines, with $\mathrm{FWHM}_{\rm H\beta, BLR} \lesssim 2000~\mathrm{km~s^{-1}}$, weak forbidden-line emission (typically $[\mathrm{O\,III}]\lambda5007/\mathrm{H}\beta_{\rm tot} < 3$), and prominent optical Fe\,\textsc{ii} multiplet emission (\citealt{Osterbrock_Pogge_1985, Goodrich89}). They are generally associated with relatively low-mass BHs ($\rm M_{\rm BH}\sim10^{7}M_\odot$) and $\rm L_{\rm bol}\sim10^{44.7-44.9}$ (\citealt{tiwari_26}). Despite their narrow line widths, NLSy1s are unobscured AGN hosting BLRs and are commonly interpreted as systems accreting at high Eddington ratios onto comparatively low-mass SMBHs. However, orientation effects and BLR geometry may also contribute to their observed line widths. In the optical, the broad H$\beta$ component is often well described by a Lorentzian profile.

Identifying NLSy1 analogues at higher redshifts is observationally challenging because the classical optical diagnostics shift out of the observed-frame optical band. Searches for direct counterparts in the SDSS-I/II data were largely unsuccessful. Instead, many narrow-line objects were found to exhibit strong continua and prominent \feii\ emission, suggesting that they are not obscured type-II AGN but rather resemble high-redshift analogues of NLSy1s \citep{Alexandroff_2013, onoue_2019}. In these sources, rest-frame UV lines such as Mg\,\textsc{ii} are commonly used as proxies for \Hb. Objects with FWHM$_{\rm Mg\,\textsc {ii}} \lesssim 2000~\mathrm{km~s^{-1}}$ and strong \feii\ emission have therefore been proposed as high-$z$ NLSy1 candidates.

In this context, it is particularly interesting to assess whether J0859 can be considered a high-redshift analogue of NLSy1s, as previously suggested based on UV data (\citealt{onoue_2019}), or whether it instead exhibits more standard properties of a QSO. 
J0859 exhibits a relatively broad H$\beta$ profile, with FWHM\,=\,3280\,\kms, above the typical upper limit adopted for NLSy1s. In addition, the BH mass derived in this work is $\rm M_{\rm BH}=(4.2^{+9.0}_{-3.1}) \times 10^{8}\,M_\odot$ placing J0859 towards the upper end of the BH mass range usually found in this population. 
Another relevant diagnostic is the relative strength of the forbidden \oiii\ emission. We find an \oiii/\Hb\  ratio of $\approx1$, placing J0859 within the range of values characteristic of NLSy1s. An additional diagnostic is the strength of the optical \feii\ emission. By integrating the \feii\ emission over 4434\,--\,4684~\AA\ (see Sect.~\ref{analysis}) and comparing it with the total \Hb\ flux, we obtain a ratio of $\approx 0.1$, significantly below the values commonly found in NLSy1s, which are typically above 0.5. 

\begin{figure*} [hbt!]
\centering
\includegraphics[width=0.57\linewidth]{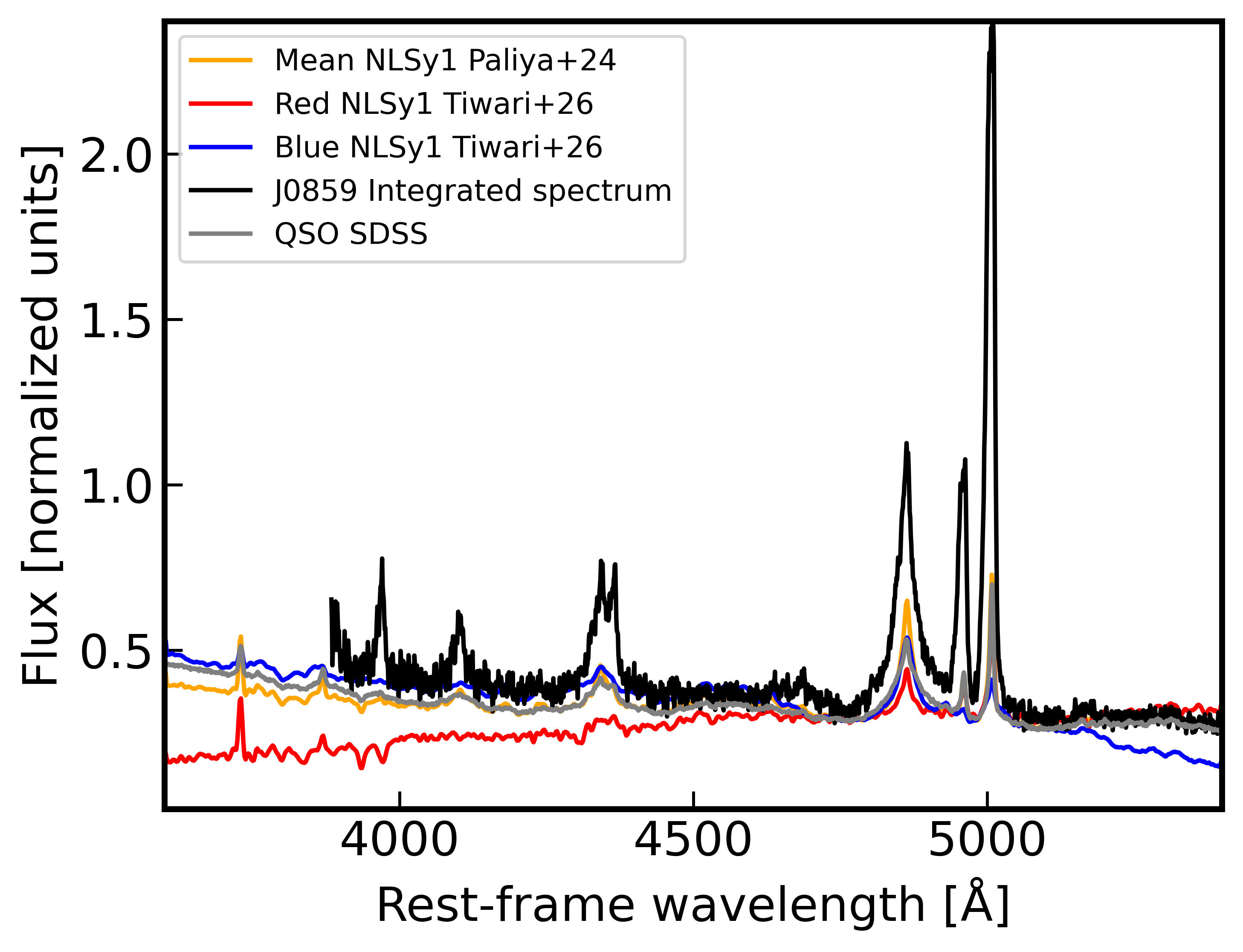}
\caption{Spectrum NLSy1. In black we show the integrated spectrum of J0859. We compare the spectrum with the composite of all the NLSy1 in \cite{paliya24} (orange line). In red we show the composite spectrum of NLSy1s from the \cite{paliya24} sample, that exhibit host-galaxy- dominated spectra with a low-luminosity AGN core, classified as red NLSy1 (\citealt{tiwari_26}). In blue we show the composite spectrum of NLSy1s from the \cite{paliya24} sample which are highly luminous galaxies with enhanced AGN activity, bluer continua and have stronger \feii\ emission, from \cite{tiwari_26}. We also include the composite QSO spectra from the SDSS (\citealt{Vandenberk_2001}). All the spectra are normalized to the continuum at 4760 \AA. 
}
\label{fig:nlsy1}
\end{figure*}

In Fig.~\ref{fig:nlsy1}, we compare the integrated spectrum of J0859 with the composite QSO spectra from SDSS (\citealt{Vandenberk_2001}) and the mean spectrum of NLSy1s (\citealt{paliya24}). We also show the two NLSy1 subclasses discussed by \cite{tiwari_26}: red NLSy1s, which are dominated by the host-galaxy spectrum and have a low-luminosity AGN core, and blue NLSy1s, which are more luminous systems with enhanced AGN activity, bluer continua, and stronger \feii\ emission. The continuum of J0859 is similar to that of the mean composite SDSS QSO spectra and of the mean NLSy1s template, but it differs from the two \cite{tiwari_26} templates. The red NLSy1 template rises with wavelength blueward of the normalization wavelength (4760\AA), i.e. it is redder than J0859 in that range, while the blue NLSy1 template shows a steeper decline at wavelengths redward of 4760\AA. Relative to the continuum, the \Hb\ and \oiii\ lines of J0859 are stronger than those of the NLSy1s and composite SDSS QSO spectrum, and their FWHM is broader. 

Overall, these results prevent us from establishing a clear analogy between J0859 and the NLSy1 population. We therefore classify J0859 as a low-luminosity QSO rather than as a confirmed high-redshift NLSy1 analogue. Its properties nonetheless make it a rare example of such a source among JWST observations at these epochs, although further examples may exist (\citealt{Gloudemans_26}).

\section{Galaxy at $z\approx2$} \label{galaxyz2}

The IFU data cube of J0224 revealed the presence of an additional source located at a projected angular separation of 0.492\arcsec\ (corresponding to a physical distance of 2.7\,kpc). The galaxy is located at $\Delta$RA = 0.154\arcsec\, $\Delta$Dec = 0.487\arcsec\, with respect to the center of the QSO. 
This source was previously reported as a nearby galaxy blended with the QSO nucleus, at an angular separation of 0.54\arcsec\ (\citealt{li_ho26}), obtaining a constrained photometric redshift of $z\sim3.5$ with NIRCam imaging in the F115W, F200W, and F356W filters. 

\begin{figure*} [hbt!]
\centering
\includegraphics[width=1\textwidth]{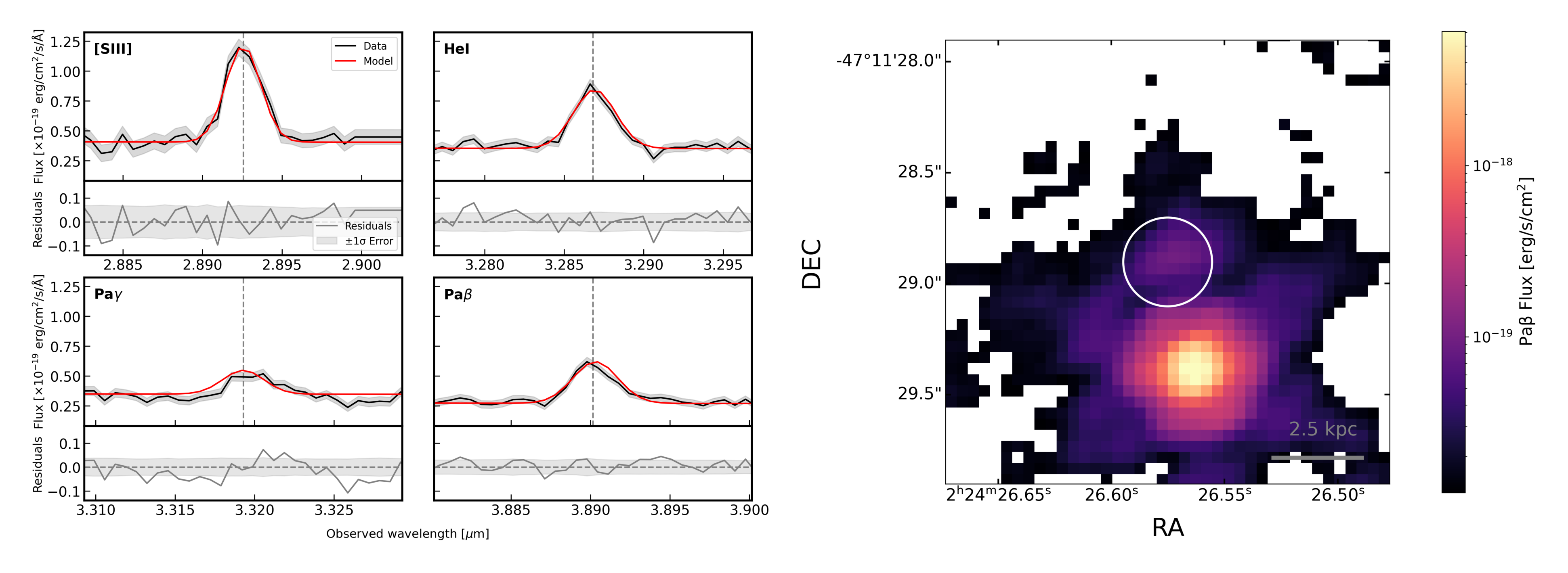}
\caption{Left panels: Main emission lines [S\,\textsc{iii}], He\,\textsc{i}, Pa$\gamma$, and Pa$\beta$ observed in the galaxy in the FoV of J0224. The black line represents the NIRSpec spectrum. The red line represents the Gaussian fitting. Also shown are the residuals of the fitting together with the 1$\sigma$ errors. Right panels: Line map from the full data cube integrated from 3.87 to 3.91 $\mu$m. The white circular aperture corresponds to the galaxy at $z\approx$\,2 at a projected distance of 0.492\arcsec\ from the center of J0224.}
\label{fig:pabeta_flux_map}
\label{fig:fiited lines gal}
\end{figure*}

We identified the galaxy through its prominent emission in the wavelength channels at 2.89, 3.29, 3.32, and 3.89 $\mu$m. Those wavelengths correspond to the lines [S\,\textsc{iii}], He\,\textsc{i}, Pa $\gamma$, and Pa$\beta$, respectively for a galaxy at redshift $z=2.03410\pm0.00008$. We first extracted a circular aperture of radius 0.15\arcsec\ (see Fig.~\ref{fig:pabeta_flux_map}) and fitted the integrated spectrum of the galaxy with a fixed velocity and width for all the emission lines. The corresponding fitting of the emission lines is shown in Fig.~\ref{fig:fiited lines gal}.

We note that the emission line fluxes were corrected for dust attenuation using the \cite{Cardelli+89} extinction law. The color excess E(B-V) nebular is 0.67. Assuming Case B recombination and a temperature of 10,000\,K, the theoretical ratio H$\alpha$/Pa$\beta$ ratio is 17.4, (\citealt{Osterbrock+Ferland+06}) and thus, we calculate the SFR using the H$\alpha$ derived formula, extrapolated (\citealt{Kennicutt-Evans+12}) getting that SFR\,=\,5.36\,$\rm M_\odot yr^{-1}$. We compare this value with the Main Sequence of galaxies at this redshift (\citealt{he+26}) and thus the expected stellar mass will be M${_\star} \approx 2\times 10^9\,\rm M{_\odot}$, which would be compatible with the value reported in \cite{li_ho26} as they expected a M${_\star} \approx 1.6\times 10^{10}\, \rm M{_\odot}$ but with a photometric redshift of 3.5, thus with our spectroscopic redshift of $z=2.03410\pm0.00008$, we would obtain a value of M${_\star} \approx 4\times 10^9\,\rm M{_\odot}$.

We also estimated the dynamical mass of the galaxy (\citealt{bellocchi2013}). The FWHM values reported are corrected for instrumental broadening through deconvolution with the instrumental line spread function (\citealt{shajib+25}) and the effective radius of the galaxy is obtained mapping the Pa$\beta$ and  modeling with a 2D Gaussian, obtaining a FWHM$_{x}$\,=\,0.28\arcsec\ and FWHM$_{y}$\,=\,0.23\arcsec, and finally circularizing the profile, getting a radius of 0.13\arcsec. We do not apply any inclination correction. Thus the dynamical mass that we obtain is  $\rm M_{dyn}=1.3\times 10^{10}\,M_\odot$



The nature of the source is further assessed using near-infrared emission-line diagnostics. We compute the line ratios [S\,\textsc{iii}]/Pa$\gamma$ as a function of [\feii]/Pa$\beta$ and [S\,\textsc{iii}]/Pa$\beta$ as a function of [\feii]/Pa$\beta$, commonly used to distinguish between star-forming regions and AGN-dominated excitation (\citealt{calabro+23}). We derive an upper limit for [\feii]. The measured values are: 
log([S\,\textsc{iii}]/$\mathrm{Pa}\gamma) = 0.79$, 
log([\feii]/$\mathrm{Pa}\beta) < -1.29$ and
log([S\,\textsc{iii}]/$\mathrm{Pa}\beta) = 0.47$. These ratios are consistent with excitation dominated by stellar photoionization, placing the source firmly in the star-forming regime according to standard near-infrared diagnostic diagrams presented in \cite{calabro+23}. This supports a classification of the galaxy as a star-forming system rather than an AGN-dominated or shock-excited object.

We calculate the metallicity of the galaxy using the S3 ([S\,\textsc{iii}] 9071,9533/ H$\alpha$) as a diagnostic as metallicity indicator, introduced by \cite{sanders_2026}. We use the relation presented in \cite{rosales-ortega26} and we get 12+log (O/H)=8.26. 

\

\end{appendix}

\end{document}